\documentclass[12pt,a4paper]{article}

\usepackage{flonat-wp}
\usepackage[harvard]{flonat-bib}
\usepackage{placeins}%

\title{The Price of Last Place: How a Vote Against Can Reduce Polarization}

\author{Tristan Boedts\thanks{University of Warwick, Coventry, United Kingdom. The authors contributed equally to this work. Emails: \href{mailto:tristan.boedts@warwick.ac.uk}{tristan.boedts@warwick.ac.uk} and \href{mailto:florian.burnat@warwick.ac.uk}{florian.burnat@warwick.ac.uk}.} \and Florian A. D. Burnat\footnotemark[1]}

\date{27 December 2026}

\begin{document}

\begin{titlepage}

    \maketitle

    \begin{abstract}
\noindent Elections, social media platforms, and popularity contests mostly count only expressions of support, rewarding candidates who stand apart from the center once a field is crowded. Does adding one vote against reverse this polarization? Measuring polarization as positional dispersion, or how far candidates stand from the median voter, we study candidates who choose positions to maximize their net score when each voter awards one point to the nearest candidate and deducts $c$ points from the furthest. The weight $c$ runs from $0$ (plurality, votes for only) to $1$ (equal weight for and against). Combining equilibrium analysis with simulations of how candidates adjust, we establish three results. First, counting only votes for drives polarization: in our simulations, fields of five or more candidates spread away from the median voter in almost every setting. Second, a vote against falls on the outermost candidates and pulls such a field back toward the median, roughly in proportion to its weight; intermediate weights narrow the spread while leaving room on either side, and only at $c=1$ can three or more candidates converge on the median (with two, the vote against changes nothing). Third, below $c=1$ a large field on an electorate with few peaks has no equilibrium, so candidates keep moving within a narrower band. In a crowded field, counting only support generates polarization; adding a vote against reduces it.

        \bigskip
\noindent\textbf{Keywords:} spatial voting, best-worst voting, polarization, multicandidate competition, negative voting, social media

\noindent\textbf{JEL Codes:} D72, D71, C72
    \end{abstract}

\setcounter{page}{0} \thispagestyle{empty}

\end{titlepage}

\clearpage

\onehalfspacing

\section{Introduction}\label{sec:intro}

A great many collective decisions are taken by counting expressions of support and nothing else. For example, in a proportional election each voter marks one party and the marks are added up. On a social media platform a post rises because people liked or shared it. In a popularity contest such as the Eurovision Song Contest each country's televote awards points to a handful of entries and nothing to the rest. These mechanisms differ in almost every respect that usually interests students of voting, yet they agree on one design choice: a participant can express support but cannot express opposition on equal terms. This paper examines what changes if they can: every participant is given \emph{one vote for and one vote against}. Does the vote against reduce polarization, increase it, or leave it as it was? We study this question in the standard spatial setting: a fixed electorate is spread along a left-right line and votes sincerely, and a fixed number of candidates, three or more, choose positions to maximize their net score (votes for minus weighted votes against). \S\ref{sec:limitations} discusses what lies beyond that setting.

\begin{figure}[t]
\centering
\includegraphics[width=0.9\linewidth]{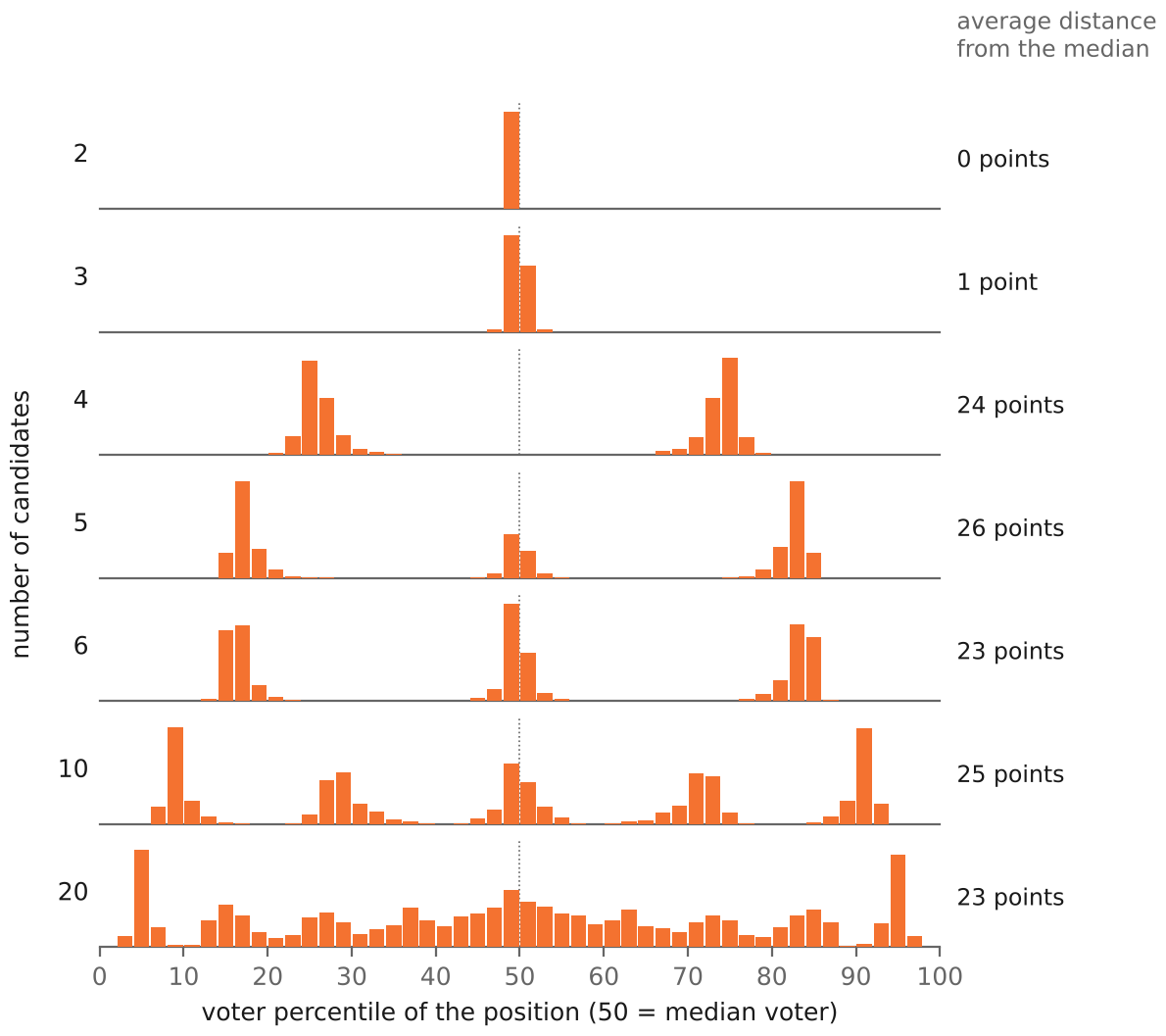}
\caption{Where candidates stand when only votes for count, on a normal electorate, with 2 to 20 candidates. Bars: the share of time candidates spend at each position, given as the percentile of voters to its left (50 is the median voter). Right: the average distance of a candidate from the median voter, in percentile points. Simulated paths under the local rule, not equilibria (\S\ref{subsec:general-m}, Appendix~\ref{secA:numerical}).}
\label{fig:intro}
\end{figure}

\paragraph{What votes for alone do.}
Figure~\ref{fig:intro} shows what counting only votes for does to where candidates stand. Voters are spread along a left-right line, most of them near the center, as in a normal distribution, and each votes for the nearest candidate. Candidates move one at a time to whatever nearby position wins them more votes. Positions are given as percentiles of the electorate: $50$ is the median voter, a candidate at the $70$th percentile stands further out than one at the $55$th, and one at the $100$th stands at the extreme. With two candidates both stand at the median, the familiar result of \textcite{Downs1957-zj}, and three stay close to it without settling. From four candidates on the picture changes. The candidates spread out, and the average candidate stands about a quarter of the electorate away from the median voter, $23$ to $26$ percentile points. Ten candidates reach out to the $9$th and $91$st percentiles, twenty to the $5$th and $95$th. With five or six, one candidate often stands near the median between groups further out, but the field as a whole stays wide. In an election the candidates are parties and the votes are ballots; on a social media platform they are posts and likes. In both, a rule that counts only support rewards a candidate for moving away from the center once the field is crowded.

\paragraph{Why a vote against might matter.}
Consider a competitor at a position that thirty percent of the population likes and seventy percent rank below every alternative on offer. Under a rule that counts only votes for, those facts are not commensurable: the thirty is recorded, the seventy is not. If the rest of the support is divided among several rivals, none clearing thirty, the competitor wins, and nothing in the mechanism registers that most of the electorate would have preferred any of the others. Add one vote against and the same competitor still collects its thirty percent of support but now pays for up to seventy percent of opposition. A competitor choosing a position responds to the prices it faces. Under such a rule the price of alienating a majority is zero. That is the argument for expecting a vote against to pull competitors inward.

\paragraph{The classical answer covers two candidates.}
The classical answer to where competitors stand is the textbook version of \citeauthor{Hotelling1929-jo}'s \citeyearpar{Hotelling1929-jo} argument: two sellers on a line both move to the middle. Hotelling drew the political analogy himself, and \textcite{Downs1957-zj} developed it with a condition: two parties converge when the electorate is unimodal with most of its mass near the mode, and stay apart when voters are massed at the extremes. In his account they stay apart because extremists abstain if both become alike \parencite[pp.~118--119]{Downs1957-zj}, and our model rules that out. The idea that the shape of the electorate decides between convergence and dispersion is thus as old as the spatial model of politics. What changes with more than two competitors is that convergence is no longer on offer, as \textcite[Appendix~C]{Chamberlin1962-gr}, first published in 1933, argues for sellers and parties. \textcite{Lerner1937-yf} showed that with three competitors on a uniform line no configuration is stable, and \textcite{Cox1987-kj} that plurality has no convergent equilibrium with three or more candidates, whatever the electorate.

\paragraph{What we establish.}
The ballot studied here is the smallest addition to the plurality ballot that lets a voter both support and oppose: each participant keeps its vote for and receives one vote against, cast on the alternative it ranks last and counted at weight $c\in[0,1]$. Unlike approval voting, best-worst voting, as this rule is known, always singles out a favorite; unlike a full ranking, it adds only a single vote against (\S\ref{sec:lit}). We call $c$ the \emph{weight} of the vote against, or simply the weight: it is what a candidate is charged for each voter who ranks it last. This price of last place is all that separates the rule from plurality, where being a voter's last choice costs no more than being the second. At $c=0$ nothing is charged and the rule is plurality. At $c=1$, which we call par or the \emph{balanced rule}, a vote against weighs as much as a vote for. By \emph{polarization} we mean \emph{positional dispersion}: how far the candidates stand from the median voter, measured by the share of voters between a candidate and the median, as in Figure~\ref{fig:intro}. Indices of party-system polarization measure the dispersion of party positions in the same sense \parencite{Dalton2008-fd}. The dispersion of voters' own views is a different matter \parencite{DiMaggio1996-fk}. On a line, the candidate furthest from any voter is always one of the two outermost, so opposition falls entirely on the extremes without anyone aiming it there. With two candidates the vote against changes no best reply, and both stand at the median at every weight. With three or more, all standing at the median is an equilibrium when a vote against weighs as much as a vote for, $c=1$, and is not one when it weighs less, $c<1$ \parencite{Cox1987-kj}. For $c<1$, which we call below par, three or more candidates cannot all converge, so the question is whether any dispersed profile is stable. We prove results for a field of any size and exact results for four and five candidates (\S\ref{sec:model}). Where fields do not settle, we simulate how candidates move.

\emph{Any number of candidates from three.} An electorate whose density rises and falls strictly, with $n$ peaks, has no equilibrium with more than $2n$ candidates at any weight below par. Wherever a field settles, at least a share $c$ of the voters lies beyond its outermost candidates, so the heavier the vote against, the less room there is for a wide field (\S\ref{subsec:anym}, \S\ref{subsec:general-m}).

\emph{Four candidates.} Among fields of three or more, four is the smallest that can have an equilibrium below par. Every equilibrium consists of two pairs of candidates at the $(1+c)/4$ and $(3-c)/4$ quantiles of the electorate, equidistant from the median. The weight moves the pairs, and the electorate between them decides whether they can stay. An electorate can therefore sustain them at high weights only, at low weights only, at all of them or at none. An electorate whose density rises strictly to a single peak and falls strictly after it has no equilibrium at any weight below par (\S\ref{subsec:thmA}, \S\ref{subsec:thmB}).

\emph{Five candidates.} Every equilibrium has one candidate at the median and pairs at the $(1+2c)/6$ and $(5-2c)/6$ quantiles. Four candidates need an inequality between two groups of voters, and five need an equality. An equilibrium with five is therefore the exception: the uniform electorate has one, and none of the normal, Laplace, Student $t_3$ and two-peaked electorates we check does (Appendix~\ref{secA:numerical}).

\emph{Larger fields.} When candidates do not settle they keep moving, outward and back again. We simulate two adjustment rules, with up to twenty candidates on six electorates. With five or more candidates the field is narrower at $c=0.75$ than at plurality in $59$ of $60$ settings, and at $c=1$ every field converges on the median. With four the answer depends on the adjustment rule (\S\ref{subsec:general-m}).

Two lines of work frame the contribution. \textcite{Eaton1975-qa} and \textcite{Hermsen1992-bs} treat plurality, $c=0$, under general densities, and \textcite{Cahan2018-vb} treat every weight under a uniform electorate. The structure result joins the two and uses their arguments. For four candidates we add the quantiles and the exact existence condition for a general electorate when $c>0$, and the dependence of existence on the weight. For any number of candidates, we carry the local conditions of these papers and the peak count of \textcite{Eaton1975-qa} from plurality to every weight below par (\S\ref{sec:lit}).

\paragraph{Scope.}
To isolate the effect of the counting rule we hold the rest of the setting fixed: positions lie on one dimension, voters are sincere and all vote, and a fixed number of candidates maximize their net score (\S\ref{sec:limitations}). The results build on Lemma~\ref{lem:extremes}, which places all opposition on the two outermost positions. In several dimensions, too, under Euclidean distance, the candidate furthest from any voter stands on the outer edge of the field, although that edge can hold more than two positions. Voters who vote against tactically may choose someone other than the furthest candidate. Whether our results extend to these settings, and to other electoral systems, is a question for further work; Appendices~\ref{secA:strategic} to~\ref{secA:geometry} set out what is open.

\section{Related literature}\label{sec:lit}

\paragraph{Plurality with a general electorate.}
\textcite{Eaton1975-qa} study share-maximizing firms on a line, which is the plurality case, $c=0$, of the game studied here, except that no two firms may share a location. With a variable density (their Model~3) they list four conditions: no firm's whole market is smaller than another's long-side market; peripheral firms are paired; an unpaired interior firm has equal density at its two market boundaries; and a paired firm has at least as much density at its short-side boundary as at its long-side one. They conclude that a density rising strictly from each end of the market to a single mode has no equilibrium with more than three firms. On a density that is nowhere flat, the number of firms cannot exceed twice the number of modes. That equilibrium depends on the shape of the electorate is their point, made for plurality. We build on these conditions in two ways. The first is the weight. Their local conditions on interior firms hold unchanged at every weight below par, the outer pairs obey one identity that contains the weight, and their count follows under a different assumption on the density (Propositions~\ref{prop:general} and~\ref{prop:interior}, Theorem~\ref{thm:peaks}). The second is a global condition. Their four conditions are stated as necessary and sufficient, with the sufficiency proof omitted, but none of them tests a relocation into the middle of a gap. Proposition~\ref{prop:el} in Appendix~\ref{secA:proofs} gives a density on which four firms paired at the quartiles satisfy all four conditions, yet a firm that relocates to the center raises its market from $\tfrac14$ to about $0.48$. For a general distribution, \textcite{Hermsen1992-bs} give necessary and sufficient conditions, among them that no relocation may collect more votes than any party has. For four candidates this is the missing condition, and it is Lemma~\ref{lem:binding} at $c=0$. \textcite{Fournier2019-ki} shows that four firms in equilibrium stand in pairs at the quartiles with the median midway between them. For a uniform distribution, the positions go back to \textcite{Lerner1937-yf} and \textcite{Selten1979-tc}.

\paragraph{Best-worst rules with a uniform electorate.}
Best-worst rules are characterized axiomatically by \textcite{Garcia-Lapresta2010-ka} and \textcite{Kurihara2018-dn}, and the rule that counts only last places by \textcite{Baharad2005-rd}. \textcite{Cahan2018-vb} characterize the equilibria of the same game for every weight, with voters uniform on an interval. Convergent equilibria exist if and only if $c\ge1$, a result they credit to \textcite{Cox1987-kj}. For $c<1$ the outermost positions hold exactly two candidates each, no position holds more than two, and the spacing, though not the configuration, depends on $c$. The first two facts hold for every electorate (Propositions~\ref{prop:general}(a) and~\ref{prop:interior}(a)). Four candidates stand in pairs at $(1+c)/4$ and $1-(1+c)/4$. \textcite{Cahan2017-lp} treat non-convergent equilibria of general scoring rules and \textcite{Cahan2018-fk} weakly concave ones, both under uniformity. On non-uniform electorates \textcite[Section~5]{Cahan2018-vb} make three informal remarks: small deviations from uniformity ``would normally lead to nonexistence'' of dispersed equilibria; a uniform equilibrium survives any reshaping of the tails beyond the outermost candidates that keeps the mass in each tail; and an electorate that is uniform around the median has equilibria for $c$ close to $1$. For four candidates our results make the first and third remarks exact, and refine them (Corollary~\ref{cor:curv}, Remarks~\ref{rem:asym} and~\ref{rem:limit}).

\paragraph{Convergence and non-existence more broadly.}
\textcite{Cox1987-kj} characterizes the convergent equilibria of scoring rules for an arbitrary electorate and shows plurality to be alone among commonly discussed procedures in having no centrist multicandidate equilibrium. \textcite{Osborne1993-rm} shows that with three or more candidates who maximize their plurality, the margin over their strongest rival, there is no equilibrium for almost every single-peaked density. His candidates differ from ours, so our non-existence result for strictly single-peaked electorates (Proposition~\ref{prop:general}), which also holds for any number of candidates from three, is a counterpart for share-maximizing candidates under best-worst rules and does not contain his as a special case. \textcite{Ronayne2018-mj} restores an equilibrium for some unimodal electorates by fixing two candidates at the extremes. \citeauthor{Black1948-un}'s \citeyearpar{Black1948-un} theorem, that the median alternative wins a majority vote, concerns fixed alternatives. When candidates choose their positions, the median outcome reappears under the balanced rule (Proposition~\ref{prop:median}). When each voter may vote for up to $k\ge2$ candidates, an equilibrium exists for a class of electorates that includes every log-concave one \parencite{Xefteris2016-qk}. Under a runoff, convergence returns \parencite{Haan2001-zj}, and equilibria with two positions exist for any electorate \parencite{Brusco2012-yv}; see also \textcite{Osborne1996-il} and \textcite{Bordignon2016-uz}. \textcite{Cox1990-ea} sorts electoral systems by whether they pull candidates toward the center or away from it \parencite[see also][]{Myerson1999-gq}.

\paragraph{Approval and ranked ballots.}
Two better-known ideas are closest to ours. \emph{Approval voting} \parencite{Brams1978-ey} enlarges the positive channel. A voter can approve every candidate but one, which, as Brams and Fishburn note for negative voting, has the same effect as a vote against that one. A voter who does so, however, can no longer single out a favorite, so support and opposition are not both available at full weight. This is the case condition~(ii) of Definition~\ref{def:positive} allows: approval can price last place, but only on a ballot that gives up the favorite. \textcite{Felsenthal1989-yw} and \textcite{Alcantud2014-yv} study ballots on which a voter may approve of each candidate, disapprove of it or do neither. \emph{Ranked ballots} ask each voter for a full ordering. Rules that score an ordering position by position, the Borda count among them, are the scoring rules whose spatial equilibria \textcite{Cox1987-kj} and \textcite{Cahan2017-lp} study. Best-worst voting is the member of that family that uses only the top and the bottom of the ordering. Rules that count an ordering by elimination are not scoring rules, and we do not treat them. They include the alternative vote, for which \textcite{Tomlinson2024-jf} prove a moderating effect relative to plurality on a line, and the Coombs rule, which eliminates the candidate with the most last places \parencite{Grofman2004-pa}. \textcite{Fraenkel2004-dr} show that the alternative vote need not favor moderate parties, even when preferences are single-peaked, and \textcite{Katzman2026-ll} compare ranked choice voting under three elimination procedures.

\section{The model}\label{sec:model}

\subsection{Setup}\label{subsec:setup}
A continuum of voters is distributed on the line with cumulative distribution $F$ and a density $f$ that is continuous and positive on the interior of an interval $S$, the support of the electorate ($S$ may be the whole line). So $F$ is strictly increasing on $S$ and each quantile $Q(p)$, defined by $F(Q(p))=p$ for $p\in(0,1)$, is unique. There are $m\ge 2$ candidates, who simultaneously choose positions $x_1,\dots,x_m$ in $S$, as in \textcite{Cahan2018-vb}; when the electorate has full support this is no restriction. A voter at $y$ casts \emph{one vote for} the nearest candidate and \emph{one vote against} the furthest, the latter counted at \emph{weight} $c\in[0,1]$; ties are split equally. Candidate $i$'s payoff is its net score
\begin{equation}\label{eq:score}
  \pi_i \;=\; \mu_i^{+} \;-\; c\,\mu_i^{-},
\end{equation}
where $\mu_i^{+}$ is the mass of voters for whom $i$ is nearest and $\mu_i^{-}$ the mass for whom $i$ is furthest. Candidates maximize this score, the objective of \textcite{Cahan2018-vb}; a candidate who cares only about winning can behave differently, and we do not treat that case. At $c=0$ the rule is plurality, the positive-only case of Definition~\ref{def:positive}; at $c=1$ a vote against weighs as much as a vote for, and we call this the \emph{balanced rule}. A profile of positions is an \emph{equilibrium} if no candidate can raise its net score by a unilateral move; only pure strategies are considered. We call $f$ \emph{strictly single-peaked} if, for some $\mu$ in the closure of $S$, it is strictly increasing on $S\cap(-\infty,\mu]$ and strictly decreasing on $S\cap[\mu,\infty)$; the mode $\mu$ may be an end of $S$. Shifting or rescaling the line changes no payoff, so only the shape of $F$ matters. Unless a statement says otherwise, from \S\ref{subsec:thmB} on we take $F$ symmetric about its median, which we then place at $0$, so that $f$ is even. Appendix~\ref{secA:proofs} lists the assumptions each result uses.

\paragraph{Positive-only aggregation.}
The mechanisms named in the introduction share a single design choice: they are positive-only.

\begin{definition}[Positive-only voting system]\label{def:positive}
A mechanism aggregating preferences over a set of alternatives is \emph{positive-only} when (i)~a participant can register support for one or more alternatives; (ii)~for a participant who ranks the alternatives strictly, call a ballot \emph{sincere} if it never scores an alternative above one the participant prefers to it; some sincere ballot scores the participant's favorite above every other alternative, and a sincere ballot scores the participant's last choice below the alternative the participant ranks just above last only if it scores all alternatives but the last alike; and (iii)~an alternative's standing is an increasing function of accumulated support.
\end{definition}

Condition~(ii) is the substantive one, and the sign of a ballot mark plays no part in it. Adding $c$ to every candidate's score from each voter turns the best-worst ballot studied here, $+1$ for the voter's favorite and $-c$ for its last choice, into the scoring vector $(1+c,c,\dots,c,0)$, whose marks are all non-negative. Every candidate's total rises by the same constant, so every best reply and every equilibrium is unchanged. Condition~(ii) compares scores within a ballot, so the shift cannot change whether a rule meets it: in either form the best-worst ballot singles out a favorite and scores the last choice below the rest. What separates the rule from plurality is therefore the price of last place relative to the ranks in between: $c$ under best-worst voting, nothing under plurality. Condition~(ii) leaves room for \emph{abstention}: declining to support an alternative is not the same as opposing it. What is absent, for a participant who keeps a favorite, is a \emph{price on last place}.

\subsection{Where opposition lands}\label{subsec:lemma}
The vote against bites only at the extremes.

\begin{lemma}[Opposition lands on the extremes]\label{lem:extremes}
For any configuration $x_1\le\dots\le x_m$ with $x_1<x_m$, every voter's furthest candidate stands at $x_1$ or at $x_m$. A voter at $y$ has $x_m$ as its furthest position iff $y<\tfrac{x_1+x_m}{2}$; hence the candidates at $x_m$ share negative mass $F\!\left(\tfrac{x_1+x_m}{2}\right)$ equally, those at $x_1$ share $1-F\!\left(\tfrac{x_1+x_m}{2}\right)$, and every candidate strictly between receives none.
\end{lemma}

\begin{proof}
For a voter at $y$, $x\mapsto|y-x|$ is convex, so its maximum over $[x_1,x_m]$ is attained at an endpoint; the boundary between the two extremes is the point equidistant from $x_1$ and $x_m$.
\end{proof}

\subsection{The balanced rule and convergence}\label{subsec:convergence}
As a benchmark, price opposition at par.

\begin{proposition}[The median is a best reply under the balanced rule]\label{prop:median}
Let $m\ge2$ candidates stand at a common position $p$ and let one of them move to $t$. Under the balanced rule ($c=1$), the mover's net score is
\begin{equation}\label{eq:median}
  V(t)\;=\;\operatorname{sgn}(t-p)\Bigl(1-2F\!\bigl(\tfrac{p+t}{2}\bigr)\Bigr),\quad t\neq p,
  \qquad V(p)=0 .
\end{equation}
If $p$ is a median of $f$, then $V(t)=-\bigl|\,2F(\tfrac{p+t}{2})-1\,\bigr|\le 0$ for every $t$, so no move away from the median pays and full convergence is an equilibrium; if $p$ is not a median, some move pays.
\end{proposition}

The proof is Lemma~\ref{lem:extremes} plus a one-line mass computation (Appendix~\ref{secA:proofs}). The result is not new. \textcite[Theorem~3]{Cox1987-kj} characterizes the convergent equilibria of scoring rules for a general electorate; for the balanced rule his condition singles out the median, and for $c<1$ with three or more candidates it cannot be met. At $c=1$ the weight exactly cancels the outward pull. Below it, convergence is lost, and the argument is short enough to give.

\begin{remark}[No convergence below par]\label{rem:noconv}
Let $m\ge3$ and $c<1$, and let all candidates stand at $p$. Each earns $(1-c)/m$. A candidate who steps just to the right of $p$ earns, in the limit of a small step, $1-F(p)-cF(p)$, and one who steps just to the left earns $F(p)-c\bigl(1-F(p)\bigr)$. The two sum to $1-c$, so the larger is at least $(1-c)/2>(1-c)/m$, and it is always available: at an end of the support it is the step into the support. No convergent profile is an equilibrium, for any electorate.
\end{remark}

\begin{remark}[Two candidates]\label{rem:two}
Let $m=2$. If the candidates stand at different positions, each voter's furthest candidate is the one she does not vote for. A candidate with vote share $s$ therefore receives the votes against of the other $1-s$ and earns $s-c(1-s)=(1+c)s-c$. At a shared position each earns $(1-c)/2$, the same expression at $s=\tfrac12$. The net score rises with the vote share at every weight, so the candidates have the best replies of plurality, and the only equilibrium has both at the median. With two candidates the vote against changes the scores and no best reply.
\end{remark}

\subsection{Any number of candidates}\label{subsec:anym}
Take any number of candidates from three and a weight below par. No symmetry is assumed in this subsection. Write the occupied positions of a profile as $z_1<\dots<z_k$, the boundaries between neighbors as $b_j=\tfrac{z_j+z_{j+1}}{2}$ for $j=1,\dots,k-1$, and the midpoint of the outermost positions as $\bar z=\tfrac{z_1+z_k}{2}$. By Lemma~\ref{lem:extremes} votes against fall on $z_1$ and $z_k$ only. A candidate who stands strictly between them, or who steps a short way from a position strictly between them, receives none. The weight therefore enters a candidate's payoff only at an outermost position.

\begin{proposition}[The outermost positions]\label{prop:general}
Let $m\ge3$ and $c\in[0,1)$.
\begin{enumerate}
  \item[(a)] In every equilibrium $k\ge2$, the positions $z_1$ and $z_k$ lie in the interior of $S$ and hold exactly two candidates each,
  \[
    f(z_1)\;\ge\;f(b_1),\qquad f(z_k)\;\ge\;f(b_{k-1}),
  \]
  and
  \begin{equation}\label{eq:outer}
    2F(z_1)-F(b_1)\;=\;c\,\bigl[1-F(\bar z)\bigr],\qquad 2\bigl[1-F(z_k)\bigr]-\bigl[1-F(b_{k-1})\bigr]\;=\;c\,F(\bar z).
  \end{equation}
  In particular there is no equilibrium with three candidates.
  \item[(b)] If $f$ is strictly single-peaked, there is no equilibrium, whether or not $F$ is symmetric.
\end{enumerate}
\end{proposition}

Part~(a) extends to every electorate what \textcite{Cahan2018-vb} find for the uniform one: the outermost positions lie inside the support and hold exactly two candidates each, so three candidates have no equilibrium. For plurality and a general electorate, exactly two is Lemma~1 of \textcite{Cox1987-kj} and Corollary~3 of \textcite{Hermsen1992-bs}; at least two is Lemma~3 of \textcite{Cox1987-kj}, for any scoring rule. Part~(a) adds a density condition, which at $c=0$ is condition (3.iv) of \textcite{Eaton1975-qa} for the inner candidate of each outer pair (\S\ref{sec:lit}): the density at the pair must be at least that at the boundary with its neighbor. The identities \eqref{eq:outer} are where the weight enters the conditions on small moves. With four candidates $b_1=\bar z$, and \eqref{eq:outer} gives the quantiles of Theorem~\ref{thm:quantile} once the two pairs are shown to earn the same. For $c>0$ we know of no counterpart to part~(b).

\begin{proposition}[Positions between the outermost]\label{prop:interior}
Let $m\ge3$ and $c\in[0,1)$. In every equilibrium:
\begin{enumerate}
  \item[(a)] no position holds more than two candidates;
  \item[(b)] if a position $z_j$ with $1<j<k$ holds two candidates, its market is split equally on its two sides, $F(z_j)-F(b_{j-1})=F(b_j)-F(z_j)$, and $f(z_j)\ge f(b_{j-1})$ and $f(z_j)\ge f(b_j)$;
  \item[(c)] if a position $z_j$ with $1<j<k$ holds one candidate, $f(b_{j-1})=f(b_j)$.
\end{enumerate}
None of these conditions contains the weight.
\end{proposition}

Part~(a) is what \textcite{Cahan2018-vb} find for the uniform electorate. At $c=0$ the proposition is in \textcite{Hermsen1992-bs}, and parts of it in \textcite{Cox1987-kj} and \textcite{Eaton1975-qa} (Appendix~\ref{secA:proofs}). Conditions on longer moves can contain the weight, because a candidate who moves outside an outer pair receives votes against.

These conditions limit the size of the field. We call $f$ \emph{piecewise strictly monotone} if finitely many points divide $S$ into intervals on each of which $f$ is strictly increasing or strictly decreasing. A \emph{peak} of such a density is an interior point of $S$ at which it turns from increasing to decreasing, or a finite end of $S$ from which it decreases (the lower end) or up to which it increases (the upper end). A strictly single-peaked density has one peak.

\begin{theorem}[Peak count]\label{thm:peaks}
Let $m\ge3$ and $c\in[0,1)$, and let $f$ be piecewise strictly monotone with $n$ peaks. Then every equilibrium has $m\le2n$. A field of more than $2n$ candidates has no equilibrium at any weight below par.
\end{theorem}

At $c=0$ this is the count of \textcite{Eaton1975-qa} (\S\ref{sec:lit}). The theorem carries it to every weight below par, under a different assumption: stronger on shape, without their differentiability. The proof (Appendix~\ref{secA:proofs}) assigns candidates to peaks.

With one peak the bound is two, so no field of three or more has an equilibrium, which is Proposition~\ref{prop:general}(b). With two peaks the bound is four: a two-peaked electorate of this kind can have an equilibrium with four candidates (Example~\ref{ex:sustain}) and with no more. The theorem gives an upper bound only: a field within the bound need not have an equilibrium. And it is silent on the uniform electorate, which has equilibria for larger fields \parencite{Cahan2018-vb}.

\subsection{Four candidates: the weight fixes the quantiles}\label{subsec:thmA}
Take four candidates and a weight below par. By Proposition~\ref{prop:general}(a) each outermost position holds two of them, so an equilibrium consists of two pairs. No symmetry is assumed in this subsection.

\begin{theorem}[Structure and quantile pinning]\label{thm:quantile}
Let $m=4$ and $c\in[0,1)$. Every equilibrium consists of two pairs, $[L,L,R,R]$ with $L<R$ in the interior of $S$, placed at
\begin{equation}\label{eq:pin}
  F(L)\;=\;\frac{1+c}{4},\qquad F(R)\;=\;\frac{3-c}{4},\qquad\text{with}\quad \frac{L+R}{2}\;=\;Q\!\bigl(\tfrac12\bigr).
\end{equation}
Each candidate then earns $(1-c)/4$.
\end{theorem}

We call $[L,L,R,R]$ with the positions of \eqref{eq:pin} the \emph{pinned profile}. The weight alone fixes the quantiles at which the two pairs can stand: the lower and upper quartiles under plurality ($c=0$), and quantiles ever closer to the median as $c$ rises to $1$. The quantile levels do not depend on the shape of $F$, though the positions do, and the pairs never stand outside the interquartile range. For a symmetric electorate the midpoint condition holds automatically, the pinned profile is $[-a,-a,a,a]$ with $F(a)=(3-c)/4$, and the theorem says that no other profile, symmetric or not, can be an equilibrium.

The steps of the proof are those of \textcite{Eaton1975-qa} for plurality and of \textcite{Cahan2018-vb} for a uniform electorate; stated as quantiles, they go through for any electorate and any weight below par (Appendix~\ref{secA:proofs}).

\subsection{Four candidates: the electorate between the pairs}\label{subsec:thmB}
Theorem~\ref{thm:quantile} leaves one candidate for an equilibrium and does not say that it is one. Its proof used only steps just beside the two positions; what remains is every other position a candidate could move to. From here on $F$ is symmetric, except where a statement says otherwise, so the pinned profile is $[-a,-a,a,a]$ with $a=a(c)=Q\bigl(\tfrac{3-c}{4}\bigr)$; we call $\pm a$ the flanks. Staying earns $(1-c)/4$, which by \eqref{eq:pin} equals $F(a)-\tfrac12$.

\begin{lemma}[Deviations from the pinned profile]\label{lem:binding}
At the pinned profile, a flank candidate that moves to $t\in(-a,a)$ earns the voter mass of a window of width $a$ centered at $t/2$,
\begin{equation}\label{eq:window}
  W(t)\;=\;F\!\bigl(\tfrac{t+a}{2}\bigr)-F\!\bigl(\tfrac{t-a}{2}\bigr),
\end{equation}
and no move to a position outside $(-a,a)$ earns more than staying. Hence the profile is an equilibrium iff $W(t)\le F(a)-\tfrac12$ for every $t\in(-a,a)$. Without symmetry the same holds for the pinned positions $L<R$ of Theorem~\ref{thm:quantile} whenever their midpoint is the median: a candidate who moves to $t\in(L,R)$ earns $F\bigl(\tfrac{t+R}{2}\bigr)-F\bigl(\tfrac{t+L}{2}\bigr)$, and the profile is an equilibrium iff this is at most $(1-c)/4$ throughout $(L,R)$.
\end{lemma}

\begin{corollary}[Existence]\label{cor:existence}
Let $m=4$ and $c\in[0,1)$. An equilibrium exists iff the pinned positions are equidistant from the median, $Q\bigl(\tfrac{1+c}{4}\bigr)+Q\bigl(\tfrac{3-c}{4}\bigr)=2\,Q\bigl(\tfrac12\bigr)$, and the window inequality of Lemma~\ref{lem:binding} holds. It is then unique up to the labeling of candidates. For a symmetric electorate the first condition always holds.
\end{corollary}

\begin{remark}[Asymmetric electorates]\label{rem:asym}
Writing $M=Q(\tfrac12)$ and $s=(1-c)/4$, the first condition of Corollary~\ref{cor:existence} reads $\delta(s)=0$, where $\delta(s)=Q(\tfrac12+s)+Q(\tfrac12-s)-2M$. It holds at every weight iff the density is symmetric about the median between the lower and upper quartiles, whatever its shape outside them. If it is not, there are weights at which no equilibrium exists, whatever the window inequality says, and two facts limit how many can remain. If $f$ is differentiable at the median, then $\delta(s)=-\tfrac{f'(M)}{f(M)^3}\,s^2+o(s^2)$, so a density with $f'(M)\neq0$ has no equilibrium at any weight close enough to $1$. If $f$ is analytic on an open interval containing the interquartile range and, as here, not symmetric between the quartiles, then $\delta$ is not identically zero, so it has finitely many zeros, and an equilibrium exists at finitely many weights at most. Neither fact says that any weight survives. Numerically, none does when the blocs of Example~\ref{ex:sustain} carry mixture weights $0.505$ and $0.495$: the pinned positions are never equidistant from the median, and there is no equilibrium at any $c\in[0,1)$ (Appendix~\ref{secA:numerical}).
\end{remark}

The lemma turns existence into a question about one function. A candidate who leaves a flank for a point $t$ between the pairs gives up her share of the flank's votes, and with it all her votes against. She collects the voters nearer to $t$ than to either flank: those between $\tfrac{t-a}{2}$ and $\tfrac{t+a}{2}$, a window of fixed width $a$ that slides with $t$. Just inside her own flank the window is $[0,a]$ for a candidate from the right flank and $[-a,0]$ for one from the left, and either holds exactly what she had. So the profile survives iff no window of width $a$ centered between $-\tfrac a2$ and $\tfrac a2$ holds more voters than the window from the median to the flank. The weight enters only through $a(c)$.

\begin{theorem}[Mass-balance]\label{thm:massbalance}
At the pinned profile the gain from moving to the center is exactly
\begin{equation}\label{eq:gain}
  g(a)\;=\;W(0)-\bigl(F(a)-\tfrac12\bigr)\;=\;2F\!\bigl(\tfrac{a}{2}\bigr)-F(a)-\tfrac12
        \;=\;\int_{0}^{a/2}\! f \;-\;\int_{a/2}^{a}\! f .
\end{equation}
\begin{enumerate}
  \item[(i)] \emph{Necessity.} If the profile is an equilibrium then $g(a)\le0$, i.e.\ the \emph{mass-balance} condition
  \begin{equation}\label{eq:mb}
    \int_{0}^{a/2}\! f(u)\,du \;\le\; \int_{a/2}^{a}\! f(u)\,du
  \end{equation}
holds: the outer half of the median-to-flank interval carries at least as much voter mass as the inner half. Also $f(a)\ge f(0)$: the density at the flank is at least the density at the median.
  \item[(ii)] \emph{Sufficiency.} Suppose $f(\tfrac a2+s)-f(\tfrac a2-s)$ does not change sign on $s\in[0,\tfrac a2]$, the \emph{sign condition}, as when $f$ is monotone on $[0,a]$. Then $W$ is monotone on $[0,a)$, so the center is the only move that needs checking: the profile is an equilibrium iff \eqref{eq:mb} holds, equivalently iff $f(\tfrac a2+s)\ge f(\tfrac a2-s)$ for every $s\in[0,\tfrac a2]$.
  \item[(iii)] Without the sign condition \eqref{eq:mb} need not be sufficient (Example~\ref{ex:nonmonotone}, in its smoothed form); the exact condition is that of Lemma~\ref{lem:binding}.
\end{enumerate}
\end{theorem}

The proof is in Appendix~\ref{secA:proofs}.

At $c=0$ the condition $f(a)\ge f(0)$ is condition (3.iv) of \textcite{Eaton1975-qa} for a paired competitor; here it is evaluated at $a(c)$ instead of the quartile.

\begin{example}[Mass-balance without equilibrium]\label{ex:nonmonotone}
Take the symmetric density with relative levels $1$, $0.1$, $0.5$, $0.05$ and $0.4$ on $|x|\in[0,0.1)$, $[0.1,0.5)$, $[0.5,0.9)$, $[0.9,1)$ and $[1,2)$: a narrow spike at the median, thin shoulders, a second bump short of $x=1$ and little mass just inside it. The steps keep the arithmetic exact. The flanks sit at $a=1$ when $c=11/149\approx0.074$. Mass-balance holds with room to spare, $g(a)=-13/298\approx-0.044$. Yet a flank candidate who moves to $t=4/5$ takes a window that holds the spike and the bump together and gains $19/298\approx0.064$, so the profile is not an equilibrium. So mass-balance alone is not sufficient. The steps break the continuity the setup asks of $f$; Appendix~\ref{secA:numerical} gives a smoothed version, which has it and changes the numbers only slightly.
\end{example}

\begin{example}[An electorate that sustains the profile]\label{ex:sustain}
Take an equal mixture of two normal distributions centered at $\pm1$ with standard deviation $\tfrac12$: two blocs and a thin center. At $c=\tfrac12$ the flanks sit at $a\approx0.66$. The density rises all the way from the median to the flank, so $W$ rises with it (Theorem~\ref{thm:massbalance}(ii)); a mover can approach, but not exceed, the $0.125$ she already has, and the pinned profile is an equilibrium.
\end{example}

For two classes of electorate the question is settled at every weight.

\begin{corollary}[Two classes]\label{cor:curv}
Let $m=4$.
\begin{enumerate}
  \item[(a)] If $f$ is strictly single-peaked, whether or not $F$ is symmetric, there is no equilibrium at any $c\in[0,1)$.
  \item[(b)] If $F$ is symmetric and $f$ is non-decreasing from the median to the upper quartile, the pinned profile is an equilibrium, and the only one, at every $c\in[0,1)$.
\end{enumerate}
The uniform electorate is the boundary case of (b): $W$ is constant, and a candidate who moves anywhere between the flanks earns exactly what she had.
\end{corollary}

For (a), the window of Lemma~\ref{lem:binding} meets its bound at both ends of the gap, which requires the density at each pair to be at least the density at the median, and a single peak cannot deliver both (Appendix~\ref{secA:proofs}). Part (b) is Theorem~\ref{thm:massbalance}(ii). At $c=0$, part (a) is the result of \textcite{Eaton1975-qa} described in \S\ref{sec:lit} \parencite[see also][Theorem~4]{Hermsen1992-bs}. Proposition~\ref{prop:general}(b) carries it to every weight below par and any number of candidates from three.

Near $c=1$ the flanks are close to the median and only the local shape of the density matters. Expanding \eqref{eq:gain} about the center gives, for a density that is smooth near the median,
\begin{equation}\label{eq:curv}
  g(a)\;=\;-\frac{f''(0)}{8}\,a^{3}\;-\;\frac{f^{(4)}(0)}{128}\,a^{5}\;+\;\cdots,
\end{equation}
so as $c\to1$ and $a\to0$ the gain from moving to the center has the sign of $-f''(0)$.

\begin{remark}[The limit $c\to1$]\label{rem:limit}
Let $f$ be twice continuously differentiable near the median. If $f''(0)>0$, the density rises on $[0,a]$ for small $a$, and the pinned profile is an equilibrium for every $c$ close enough to $1$. If $f''(0)<0$, then $g(a)>0$ for small $a$, and there is no equilibrium for any $c$ close enough to $1$. If $f''(0)=0$ the second derivative decides nothing and higher-order terms take over: the density proportional to $e^{-x^4}$ has $f''(0)=0$, is strictly single-peaked, and has no equilibrium at any weight by Corollary~\ref{cor:curv}(a). So the uniform approximation that \textcite[Section~5]{Cahan2018-vb} suggest near $c=1$ fails at a peak, however flat: if $f''(0)<0$ there is no equilibrium there.
\end{remark}

\begin{figure}[t]
\centering
\includegraphics[width=\linewidth]{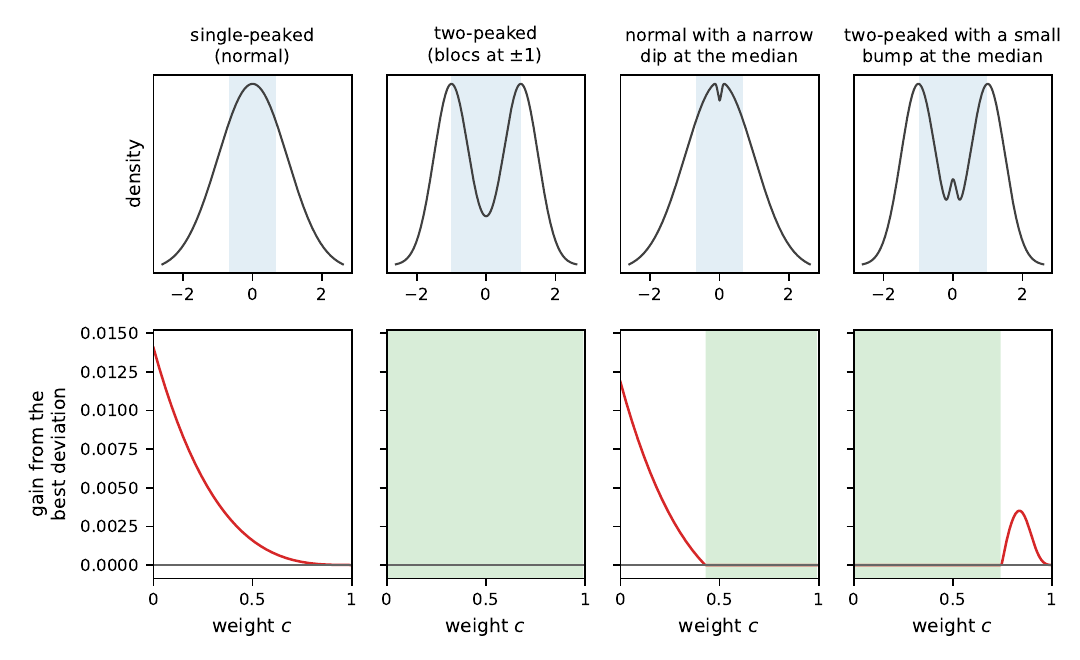}
\caption{Which weights sustain the pinned profile. Top: four symmetric electorates; the shaded band runs between the lower and upper quartiles, the widest slice the test can involve ($c=0$). Bottom: the gain from the best deviation at the pinned profile, against the weight; it is zero, and the panel is shaded, where the profile is an equilibrium. In the first and fourth panels the gain approaches zero as $c\to1$ but stays positive. Electorates and grid are given in Appendix~\ref{secA:numerical}.}
\label{fig:slice}
\end{figure}

\begin{remark}[Existence depends on the weight]\label{rem:slice}
The window inequality involves the density only on $[-a(c),a(c)]$, and $a(c)$ shrinks from the upper quartile to the median as $c$ rises. A higher weight therefore does two things: it moves the pairs inward, and it changes the part of the electorate that decides whether they can stay. For an electorate outside the two classes of Corollary~\ref{cor:curv}, the pinned profile can be an equilibrium at some weights and not at others. Figure~\ref{fig:slice} shows four cases; the thresholds below use weights from $0$ to $0.99$ in steps of $0.01$. A normal electorate sustains the profile at no weight, and the two-peaked electorate of Example~\ref{ex:sustain} at every weight on the grid. A normal electorate with a narrow dip at the median, which removes about $0.5\%$ of the voters, sustains it only from about $c=0.43$ upward. A window around the median takes in the whole dip, while the window from the median to the flank takes in half of it; once the flanks are close enough to the median, the voters missing from the dip outweigh the decline of the normal density between the median and the flank. A two-peaked electorate with a small bump at the median, holding $2\%$ of the voters, sustains the profile only up to about $c=0.74$: the window around the median takes in the whole bump, and that outweighs the rise toward the peaks once the flanks are close in.
\end{remark}

\subsection{Larger fields}\label{subsec:general-m}
The conditions of \S\ref{subsec:anym} concern small moves. Adding the longer ones gives the exact conditions for any profile to be an equilibrium (Proposition~\ref{prop:exact}, Appendix~\ref{secA:proofs}); at $c=0$ they are those of \textcite[Theorem~1]{Hermsen1992-bs}. We state two consequences, then report simulations.

\begin{proposition}[Gaps]\label{prop:halving}
Let $m\ge3$ and $c\in[0,1)$. In every equilibrium each gap between neighboring positions holds as many voters on one side of its midpoint as on the other, $F(b_j)=\tfrac12\bigl[F(z_j)+F(z_{j+1})\bigr]$ for every $j$. The candidates of the two outer pairs earn the same amount $v\le(1-c)/m$, and no candidate earns less. A lone candidate whose two neighbors are pairs earns $2v$ and stands midway between them.
\end{proposition}

With four candidates the only gap is the central one, and halving it is the equidistance condition of Corollary~\ref{cor:existence}, which a symmetric electorate meets by itself. With five or more, the gaps next to the outer pairs must be halved too, and symmetry does not do that. For plurality, \textcite[Corollary~4]{Hermsen1992-bs} show that paired candidates earn the same and a lone one at most twice as much.

\begin{corollary}[Width of the field]\label{cor:width}
Let $m\ge4$ and $c\in[0,1)$, and let $v$ be what the candidates of the outer pairs earn in an equilibrium. Then
\[
  F(z_1)\;=\;v+c\,\bigl[1-F(\bar z)\bigr],\qquad 1-F(z_k)\;=\;v+c\,F(\bar z),
\]
and the voters between the outermost positions number
\[
  \frac{m-2}{m}\,(1-c)\;\le\;F(z_k)-F(z_1)\;=\;1-c-2v\;\le\;\frac{m-3}{m-2}\,(1-c),
\]
with equality on the left exactly when every candidate earns $(1-c)/m$, and on the right exactly when every candidate between the outermost positions stands alone and earns $2v$.
\end{corollary}

So whatever the electorate, the share of voters beyond the outermost candidates is at least $c+(1-c)/(m-2)$ and at most $c+2(1-c)/m$. With four candidates the two bounds meet: all four stand in outer pairs, $v=(1-c)/4$, and the identities give the quantiles of Theorem~\ref{thm:quantile}. With five, the lone candidate earns $2v$, so the bound on the right holds with equality, $v=(1-c)/6$, and the identities give the quantiles of Theorem~\ref{thm:five} below. With more, they fix the width of the field to within $(m-4)(1-c)/[m(m-2)]$. At $c=0$ on a uniform electorate, the lower bound on $v$ behind the right-hand inequality is \textcite[eq.~(3)]{Selten1979-tc}.

\begin{theorem}[Five candidates]\label{thm:five}
Let $m=5$ and $c\in[0,1)$. Every equilibrium has one candidate at the median $M$ and two at each of two positions $L<M<R$, with
\begin{equation}\label{eq:pin5}
  F(L)\;=\;\frac{1+2c}{6},\qquad F(R)\;=\;\frac{5-2c}{6}.
\end{equation}
The paired candidates earn $(1-c)/6$ each and the lone candidate $(1-c)/3$. This profile is an equilibrium, and then the only one up to the labeling of candidates, if and only if
\begin{enumerate}
  \item[(i)] $M=\tfrac{L+R}{2}$;
  \item[(ii)] $F\bigl(\tfrac{L+M}{2}\bigr)=\tfrac{2+c}{6}$ and $F\bigl(\tfrac{M+R}{2}\bigr)=\tfrac{4-c}{6}$;
  \item[(iii)] $F\bigl(\tfrac{t+M}{2}\bigr)-F\bigl(\tfrac{L+t}{2}\bigr)\le\tfrac{1-c}{6}$ for $t\in(L,M)$, and $F\bigl(\tfrac{t+R}{2}\bigr)-F\bigl(\tfrac{M+t}{2}\bigr)\le\tfrac{1-c}{6}$ for $t\in(M,R)$;
  \item[(iv)] $F\bigl(\tfrac{t+R}{2}\bigr)-F\bigl(\tfrac{L+t}{2}\bigr)\le\tfrac{1-c}{3}$ for $t\in(L,R)$.
\end{enumerate}
For a symmetric electorate (i) holds, and (ii) is $g(a)=0$ in \eqref{eq:gain} with $a=Q\bigl(\tfrac{5-2c}{6}\bigr)$.
\end{theorem}

Conditions (iii) and (iv) are window inequalities as in Lemma~\ref{lem:binding}, (iv) for the median candidate. The uniform electorate satisfies all four conditions at every weight \parencite{Cahan2018-vb}. Beyond the uniform case we know of no earlier statement of the theorem, though at $c=0$ it follows from the conditions of \textcite{Hermsen1992-bs}. With six or more candidates the weight need not fix the positions (Appendices~\ref{secA:proofs} and~\ref{secA:numerical}).

\begin{figure}[t]
\centering
\includegraphics[width=\linewidth]{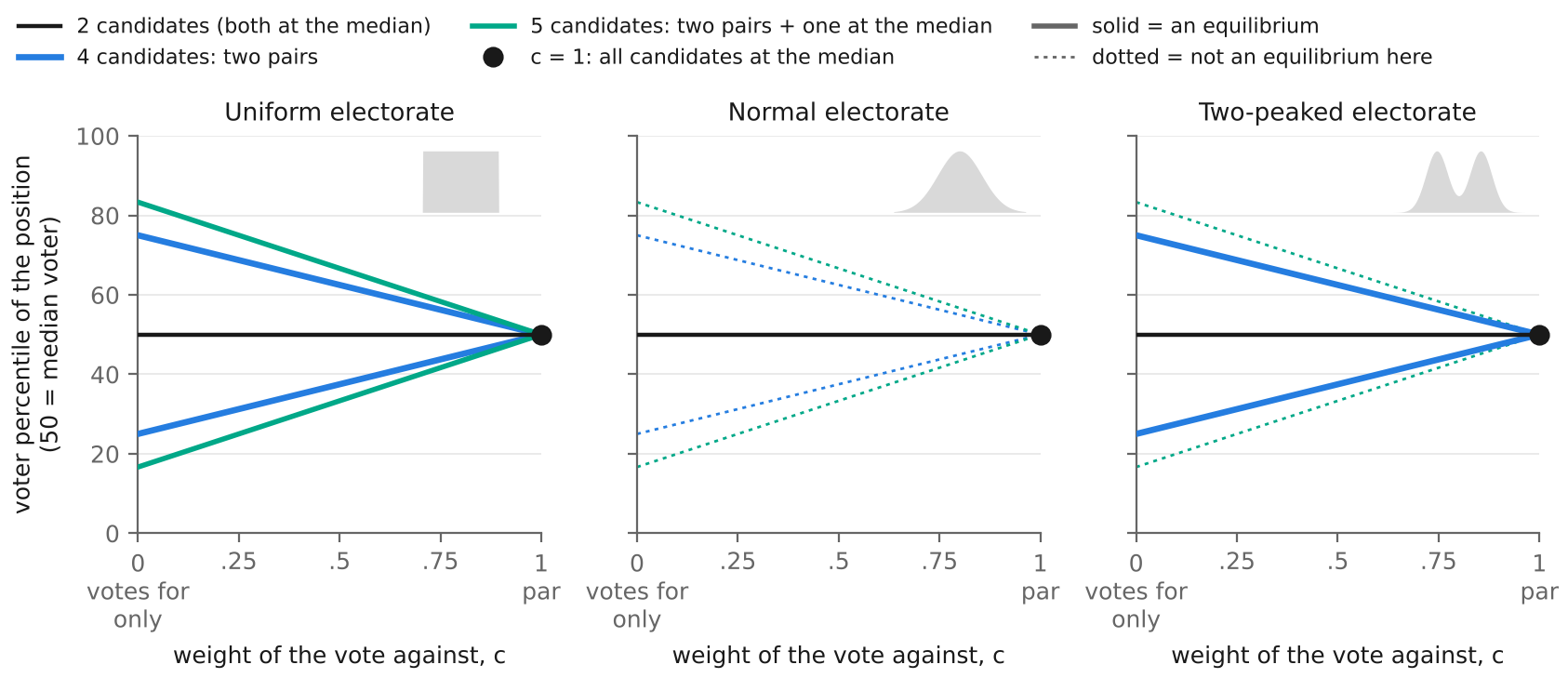}
\caption{Where candidates stand when they settle, in voter percentiles (50 is the median voter), against the weight $c$. No simulation. Solid: an equilibrium on that electorate. Dotted: the only place an equilibrium could be, which is not one on that electorate, so the candidates keep moving. Electorates as in Figure~\ref{fig:positions}.}
\label{fig:exact}
\end{figure}

Figure~\ref{fig:exact} collects the exact results: where candidates stand when they settle, against the weight $c$, and on which of three electorates they can settle at all.

\paragraph{How a field moves.}
Where there is no equilibrium, the model says that some candidate always gains by moving. It does not say where the candidates are. To describe that we simulated two adjustment rules, as \textcite{Kollman1992-qc} do for two parties. Candidates stand on a grid of $401$ positions and move one at a time, in random order. Under the \emph{global} rule a candidate moves to the best position on the grid. Under the \emph{local} rule she moves to the best position within $0.05$ standard deviations of where she stands. We ran $2$, $3$, $4$, $5$, $6$, $8$, $10$ and $20$ candidates at the weights $0$, $0.25$, $0.5$, $0.75$ and $1$ on six electorates: the uniform, the normal, the two-peaked electorate of Example~\ref{ex:sustain}, the Laplace, the Student $t_3$ and an unequal two-peaked mixture (Appendix~\ref{secA:numerical}). We measure the \emph{spread} of a field by the mean distance of its candidates from the median, in percentile points: $25$ means that the average candidate stands a quarter of the electorate away from the median voter. In a first set of runs, on three electorates and three grids, fields of five or more are again narrower at $c=0.75$ than at $c=0$ (Figure~\ref{fig:positions}, Appendix~\ref{secA:numerical}). Figure~\ref{fig:path} in Appendix~\ref{secA:numerical} follows one run move by move.

\begin{figure}[t]
\centering
\includegraphics[width=\linewidth]{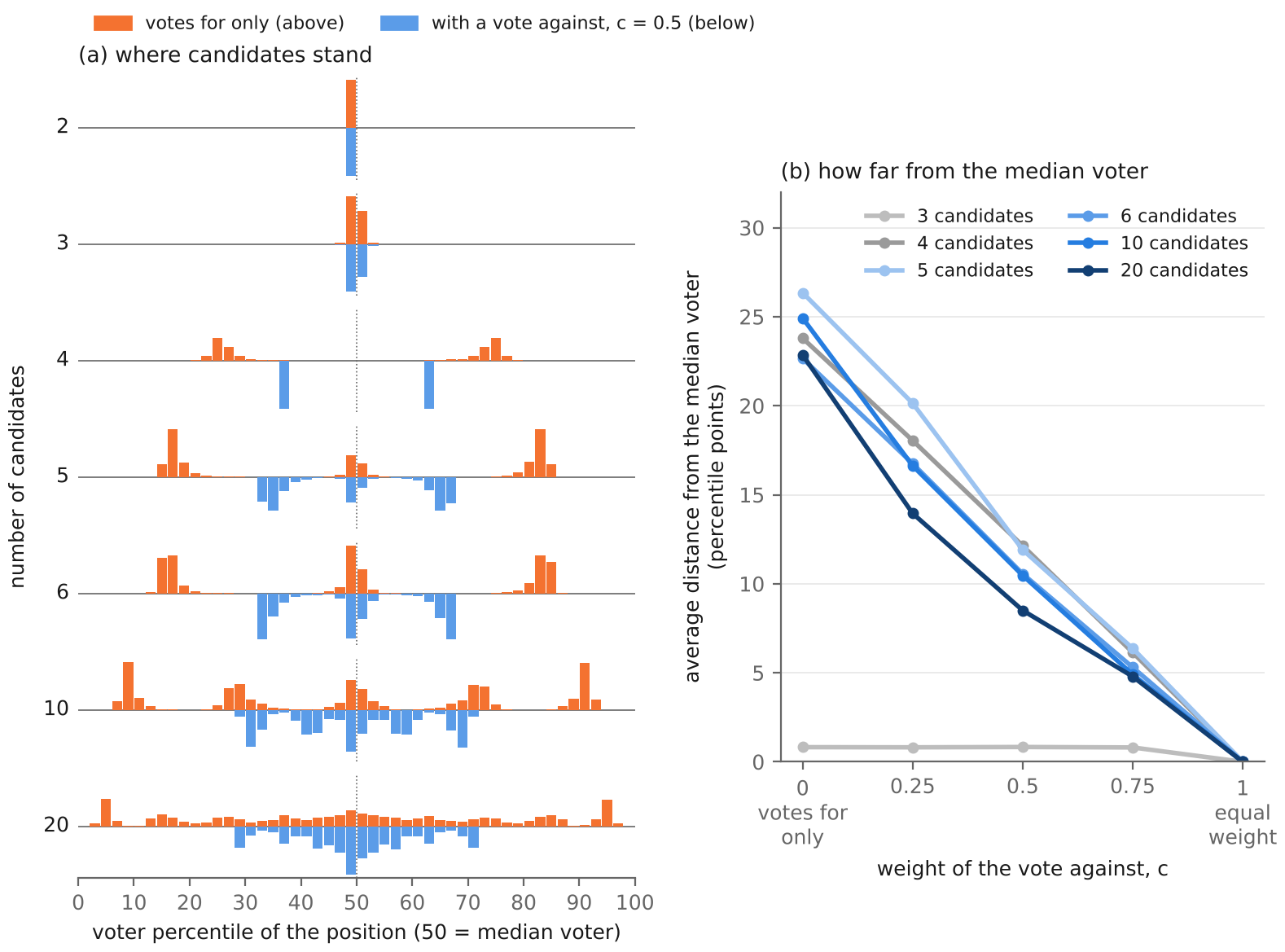}
\caption{Votes for only against a vote against, on a normal electorate. (a)~The share of time candidates spend at each position, given as the percentile of voters to its left (50 is the median voter), with votes for only (above each line, as in Figure~\ref{fig:intro}) and with a vote against at half the weight of a vote for, $c=0.5$ (below). (b)~The average distance of a candidate from the median voter, in percentile points, against the weight $c$ of the vote against. Simulated under the local rule, as in Figure~\ref{fig:intro}.}
\label{fig:with}
\end{figure}

Figures~\ref{fig:intro} and~\ref{fig:with} show the normal electorate and Figure~\ref{fig:spread-all} the uniform, the normal and the two-peaked one. Under the local rule and plurality, every field of four or more stands between $23$ and $31$ points from the median, except one Student $t_3$ field of five, at $38$, which falls to $27$ in longer runs (Appendix~\ref{secA:numerical}). The range is $14$ to $23$ points at $c=0.25$, $8$ to $18$ at $c=0.5$ and $5$ to $8$ at $c=0.75$, and at $c=1$ every field converges on the median. Under the global rule fields are narrower, with a median of $17$ points for five or more candidates under plurality and $6$ at $c=0.75$.

With five or more candidates the two rules agree. Under plurality the spread is at least $9$ points in $58$ of the $60$ settings; the exceptions are five and six candidates on the unequal two-peaked electorate under the global rule, at $2$ and $5$ points. The spread is lower at $c=0.75$ than under plurality in $59$ of the $60$, and the one exception is the field of five just named. With four candidates the rules disagree. Under the local rule the spread falls from between $23$ and $25$ points at plurality to about $6$ at $c=0.75$. Under the global rule four candidates stand within $10$ points of the median at every weight, and a vote against does not reliably bring them closer. Appendix~\ref{secA:numerical} has the figures by electorate. Two candidates stand at the median at every weight, and three stay in a pack there, with one exception (Appendix~\ref{secA:numerical}). So the simulations support a simple description. With five or more candidates, a rule that counts only votes for pushes the field away from the median voter, and a vote against pulls it back, roughly in proportion to its weight.

\paragraph{What the absence of an equilibrium means.}
The absence of an equilibrium says nothing about how far apart the candidates are, which is what the simulations describe. We do not rank a field that keeps moving against one that settles, and the model gives no ground for doing so. For plurality, \textcite{Bhaskar2025-ws} bound how close to an equilibrium a field can come.
\FloatBarrier

\section{A worked example: four candidates, two electorates}\label{sec:applications}\label{subsec:elections}
Take four candidates and two electorates with the same median: a single-peaked one, the standard normal, and a two-peaked one, the mixture of Example~\ref{ex:sustain} with blocs at $\pm1$. Table~\ref{tab:four} evaluates the pinned profile on each at $c=0$ and at $c=\tfrac12$.

\begin{table}[b]
\centering
\begin{tabular}{llcccc}
\toprule
electorate & $c$ & pairs at $\pm a$ & staying earns & best move earns & equilibrium \\
\midrule
single-peaked & $0$ & $0.674$ & $0.250$ & $0.264$ (the median) & no \\
single-peaked & $0.5$ & $0.319$ & $0.125$ & $0.127$ (the median) & no \\
two-peaked & $0$ & $1.000$ & $0.250$ & $0.250$ (beside the pair) & yes \\
two-peaked & $0.5$ & $0.663$ & $0.125$ & $0.125$ (beside the pair) & yes \\
\bottomrule
\end{tabular}

\caption{Four candidates at the pinned profile on two electorates. ``Staying earns'' is $(1-c)/4$. ``Best move earns'' is the most a candidate can get by leaving its pair, with the place it moves to; ``beside the pair'' is a limit, approached by ever smaller steps toward the median. The profile is an equilibrium when the best move earns no more than staying, judged on the exact values; the figures shown are rounded. Computed by \texttt{17\_premium\_selects\_slice.py} (Appendix~\ref{secA:numerical}).}
\label{tab:four}
\end{table}

Read the first row. Under plurality the pairs stand at the quartiles of the normal electorate, $\pm0.674$, and each candidate takes a quarter of the vote. A candidate who moves to the median takes the voters between $-0.337$ and $0.337$, which is $0.264$ of the electorate, so she moves and the profile unravels. By Corollary~\ref{cor:curv}(a) nothing else is an equilibrium either: on this electorate four candidates have no resting point at any weight below par, dispersed or convergent. Raising the weight to $\tfrac12$ moves the pinned pairs in to $\pm0.319$ and shrinks the gain from the median from $0.014$ to $0.002$, but does not remove it.

On the two-peaked electorate the same profile holds. Under plurality the pairs stand at $\pm1.000$, on the two blocs; at $c=\tfrac12$ they stand at $\pm0.663$, on the inner slopes of the blocs. In both cases the best a mover can do is step just beside her own pair, toward the median, which in the limit earns what she already has. The weight has moved the two pairs about a third of the way to the median, and they are still an equilibrium.

Figure~\ref{fig:slice} shows the same two electorates at every weight. Two cautions apply. The candidates maximize their net score and their number is fixed, so the example says nothing about who wins. And whether any real electorate resembles either one is an empirical question we do not address. In the United States, for example, the general election is a two-way race, but its candidates are first chosen in primaries that can have several. That a partisan primary electorate is closer to the second is a conjecture.

\FloatBarrier

\section{Discussion}\label{sec:discussion}

\paragraph{Choosing the weight.}
Whoever sets the voting rule also sets the weight. In our simulations, a crowded field spreads away from the median voter with votes for only; when a vote against counts as much as a vote for, the field converges there and no other position is on offer; and weights in between pull the field inward while leaving room for positions away from the median to be tried and to gain support. No choice is neutral, and plurality is itself a choice, with the weight at zero. Just as default rules influence what people choose whether or not anyone intends them to \parencite[p.~177]{Thaler2003-vk}, leaving the vote against out influences where candidates stand. Nor is everyone indifferent to it: a vote against falls on the outermost candidates, who have reason to resist it, and a body that competes under the rule it sets has a stake in the answer. Nor does putting a price on votes always bring candidates together: under quadratic voting, where voters buy votes and share in what the others pay, a voter who proposes the candidates may gain from polarized platforms \parencite{Patty2017-bz}. We do not model the choice of a weight.

\paragraph{Platforms.}
A social media feed can be read in the same terms: posts are candidates, users are voters, a like is a vote for and a downvote a vote against. A feed ranked by likes alone is then the case $c=0$, and our simulations point to polarization: in a crowded field, posts spread away from the median user even if no user changes their views. The same logic applies to the people behind the posts. Whatever their politics, public figures who take positions away from the center can gain support and pay nothing for the users who rank them last. As long as only upvotes count, the rule keeps rewarding such positions. Once a downvote counts, standing apart can still pay, but standing furthest out has a price. Real feeds are more complicated, since they personalize what users see, and users can vote only on what they are shown. How votes are counted is nonetheless a choice the platform makes, and a platform may not want a narrower field, since posts about political opponents are shared more often and platforms earn from engagement \parencite{Rathje2021-sv}. Whether a counted downvote reduces polarization in practice is a question for further studies, ideally in several settings: on platforms themselves (which differ in whether they offer a downvote, show it or count it), in laboratory experiments, and through agent-based modeling. We make no empirical claim about any platform.

\paragraph{What the model does not judge.}
The model takes no view on whether opposition is warranted or where candidates should stand.

\paragraph{Open questions.}
Four questions remain open: whether the effect of counting only votes for shows up in data from systems that count only upvotes, such as popularity contests and social media feeds; what happens when voters' own views shift toward the candidates who gain support; whether the results hold when voters divide their support and opposition over several candidates according to distance, instead of giving each to a single one; and what happens when hostile attention counts in a post's favor, as it can when a feed ranks by engagement of any kind \parencite{Milli2025-hc}, which corresponds to a weight below zero, outside the range studied here.

\section{Limitations}\label{sec:limitations}
The results that establish an equilibrium are for four and five candidates, and for four the existence analysis is for a symmetric electorate. For six or more we have the conditions a profile must meet and no criterion on the electorate alone; what we report beyond that is simulation, with two adjustment rules, six electorates and at most twenty candidates (\S\ref{subsec:general-m}). Candidates maximize their net score, choose positions inside the support of the electorate and are fixed in number. Candidates who care only about winning \parencite{Chisik2006-jt}, or who can enter and leave \parencite{Palfrey1984-ay,Greenberg1987-cz,Osborne1996-il}, are not treated, and only pure strategies are considered. Entry matters \parencite{Grosser2014-xo}: when candidates choose whether to stand, letting voters cast several votes can lead to more extreme or more polarized outcomes \parencite{Dellis2009-nv,Dellis2016-ls}, and the alternative vote to less polarization than plurality \parencite{Dellis2017-sn}. The model has one dimension, and voters are sincere and all vote. \textcite{Myerson1993-ei} compare voting equilibria under plurality, approval voting and the Borda count, and study candidate positioning with tactical voters under the first two. Our voters also choose without noise. When votes have a large enough random element, many candidates can converge without any vote against \parencite{Lin1999-ld}, and they can diverge again once voters favor some candidates, or see some as alike, for reasons other than policy \parencite{Adams1999-sh}. Three behavioral channels could weaken or reverse the conclusions and are not analyzed: opposition aimed at an alternative's prominence, a vote against that hardens the voter who casts it, and tactical votes against (Appendix~\ref{secA:strategic}).

\section{Conclusion}\label{sec:conclusion}
Does a vote against reduce polarization? In this model, yes: in a crowded field, counting only support generates polarization, and adding a vote against reduces it. With only votes for and five or more candidates, the candidates spread away from the median voter in almost every setting we simulate and never all come to rest there, reflecting polarization produced by the voting rule itself. A vote against charges the candidates that voters rank last, who on a line are always the outermost ones, and so pulls the field back toward the median, roughly in proportion to its weight. Intermediate weights narrow the spread while leaving room on either side of the median; only when a vote against weighs as much as a vote for ($c=1$) is standing at the median an equilibrium for three or more candidates, and in our simulations every field converges there. With two candidates, the vote against changes nothing. With four, the pull depends on how candidates move: if they can jump to any position, they often pack near the median already, and a vote against need not narrow the field further. Wherever candidates settle, at least a share $c$ of the voters lies beyond the outermost ones, and our simulations of five or more show the same inward pull where they do not. What a vote against does not do is make the field settle. Below $c=1$, an electorate whose density rises and falls strictly has no equilibrium with more than twice as many candidates as it has peaks. A designer who adds a vote against to a crowded field can therefore expect a narrower field, but not a still one. These are results for sincere voters on a single line; whether they survive tactical voting or more dimensions is open. Testing whether the same mechanism carries over to online feeds, where likes count as votes for and downvotes are absent or ignored, requires accounting for algorithmic curation and aimed opposition. If it carries over, adding a weighted downvote could moderate visible extremes without locking a feed onto a single viewpoint.

\section*{Acknowledgments}
The authors are grateful to Maximilian Maier for his feedback, discussions, and comments on an earlier draft.

\section*{Statements and Declarations}
\textbf{Competing interests.} The authors have no competing interests to declare. \textbf{Funding.} Tristan Boedts gratefully acknowledges PhD funding from a Warwick Business School scholarship and a Chancellor's Scholarship. The authors received no other funding for this work. \textbf{Data availability.} This paper uses no empirical data. The code, the saved simulation results, and the scripts behind the figures and tables are available at \url{https://doi.org/10.5281/zenodo.25623687}.

\singlespacing
\printbibliography

\clearpage

\onehalfspacing

\appendix

\section{Proofs}\label{secA:proofs}
Throughout, $F$ and $f$ satisfy the assumptions of \S\ref{subsec:setup}: $f$ is continuous and positive on the interior of the support $S$, an interval, and positions lie in $S$. Symmetry is assumed only where stated. A payoff ``just beside'' a position is the limit of the payoff as the size of the step goes to zero. In an equilibrium the payoff from every step is at most the payoff from staying, so the same holds for the limit.

\paragraph{Assumptions.} Lemma~\ref{lem:extremes}, Proposition~\ref{prop:median}, Propositions~\ref{prop:general} and~\ref{prop:interior} and Theorem~\ref{thm:quantile} hold for any $F$ and $f$ of that kind; Theorem~\ref{thm:peaks} adds one assumption, stated with it. From \S\ref{subsec:thmB} on we take $F$ symmetric about its median, which we then place at $0$, so that $f$ is even, except where a statement says otherwise: the last part of Lemma~\ref{lem:binding}, Corollary~\ref{cor:existence}, Remark~\ref{rem:asym}, Corollary~\ref{cor:curv}(a), Proposition~\ref{prop:halving} and Theorem~\ref{thm:five} hold for any $F$. Smoothness of $f$ beyond continuity is used in three places only: the expansion \eqref{eq:curv} and Remark~\ref{rem:limit}, which differentiate $f$ near the median, and Remark~\ref{rem:asym}, which assumes $f$ differentiable at the median and, for its finiteness statement, analytic around the interquartile range.

\paragraph{Earlier results at $c=0$.} For Proposition~\ref{prop:general}: at $c=0$ and with more than three candidates, part~(b) is the result of \textcite{Eaton1975-qa} for a density rising strictly to a single mode and, with candidates who share a position, Theorem~4 of \textcite{Hermsen1992-bs}. For $c>0$ we know of no counterpart. For a candidate at an outermost position, the payoffs of a small step inward and a small step outward add up to what the position earns. So three candidates cannot all be content there, and two can be only if both steps break even exactly, which gives \eqref{eq:outer} and requires the density condition. For Proposition~\ref{prop:interior}: at $c=0$ the proposition is Corollaries~1, 2, 5 and~6 of \textcite{Hermsen1992-bs}. Part~(a) and the equal split in~(b) are also Lemma~1 of \textcite{Cox1987-kj}. Parts~(b) and~(c) contain the two conditions of \textcite{Eaton1975-qa} for interior firms described in \S\ref{sec:lit}: a paired firm has at least as much density at the pair as at its outer boundary, and an unpaired firm has equal density at its two boundaries.

\subsection*{Proof of Lemma~\ref{lem:extremes}}
Fix a configuration $x_1\le\cdots\le x_m$ and a voter at $y$. The map $x\mapsto|y-x|$ is convex, so its maximum over the interval $[x_1,x_m]$ is attained at an endpoint; since every $x_i$ lies in that interval, $\max_i|y-x_i|$ is attained at $x_1$ or $x_m$, and no interior candidate is ever a voter's furthest. Comparing the two extremes, $|y-x_1|\ge|y-x_m|$ iff $(y-x_1)^2\ge(y-x_m)^2$, iff $2y(x_m-x_1)\ge x_m^2-x_1^2=(x_m-x_1)(x_m+x_1)$, iff $y\ge\tfrac{x_1+x_m}{2}$. Hence $x_m$ is the furthest candidate exactly for voters with $y<\tfrac{x_1+x_m}{2}$, a mass $F(\tfrac{x_1+x_m}{2})$, and $x_1$ for the complementary mass $1-F(\tfrac{x_1+x_m}{2})$. \qed

\subsection*{Proof of Proposition~\ref{prop:median}}
Let $m-1$ candidates sit at $p$ and one move to $t$; take $t>p$ (the case $t<p$ is symmetric). The mover is the rightmost candidate, so by Lemma~\ref{lem:extremes} it is the furthest for voters with $y<\tfrac{p+t}{2}$, a votes-against mass $F(\tfrac{p+t}{2})$. Its votes-for are the voters nearer to $t$ than to the cluster at $p$, i.e.\ $y>\tfrac{p+t}{2}$, a mass $1-F(\tfrac{p+t}{2})$. Under the balanced rule ($c=1$) its net score is therefore $V(t)=\bigl[1-F(\tfrac{p+t}{2})\bigr]-F(\tfrac{p+t}{2})=1-2F(\tfrac{p+t}{2})$; for $t<p$ symmetry gives $2F(\tfrac{p+t}{2})-1$, so $V(t)=\operatorname{sgn}(t-p)\bigl(1-2F(\tfrac{p+t}{2})\bigr)$. At $t=p$ all $m$ candidates coincide and split both channels equally, so $V(p)=0$. If $p$ is a median, $F(p)=\tfrac12$: for $t>p$ we have $\tfrac{p+t}{2}>p$ so $F(\tfrac{p+t}{2})\ge\tfrac12$ and $V(t)\le0$, and symmetrically for $t<p$, whence $V(t)=-\bigl|2F(\tfrac{p+t}{2})-1\bigr|\le0$. If $F(p)<\tfrac12$, then for $t\downarrow p$, $F(\tfrac{p+t}{2})\to F(p)<\tfrac12$ and $V(t)>0$: the move pays. \qed

\subsection*{Proof of Theorem~\ref{thm:quantile}}
Let $m=4$ and $c\in[0,1)$, and let the profile be an equilibrium.

\emph{Step 1: the four candidates do not share one position.} Suppose all four stand at $p$; each earns $\tfrac{1-c}{4}$. A candidate who moves to $p+\varepsilon$ is alone and rightmost. She takes the voters right of $p+\tfrac\varepsilon2$ and the votes against of those left of it, so she earns $1-F(p+\tfrac\varepsilon2)-cF(p+\tfrac\varepsilon2)$, which tends to $1-F(p)-cF(p)$. One who moves to $p-\varepsilon$ earns in the limit $F(p)-c\bigl(1-F(p)\bigr)$. The two limits sum to $1-c>2\cdot\tfrac{1-c}{4}$, so one of them exceeds the payoff from staying. If $p$ is an end of $S$, that one is the step into $S$, whose limit is $1$.

\emph{Step 2: each outermost position holds at least two candidates.} Suppose one candidate stands alone at the leftmost position $x_1$. Let $x_2>x_1$ be the next occupied position and $x_r$ the rightmost one. By Lemma~\ref{lem:extremes} she earns $F(\tfrac{x_1+x_2}{2})-c\,\bigl[1-F(\tfrac{x_1+x_r}{2})\bigr]$. At any $t\in(x_1,x_2)$ she is still alone and leftmost and earns $F(\tfrac{t+x_2}{2})-c\,\bigl[1-F(\tfrac{t+x_r}{2})\bigr]$. The second term is no smaller than before. The first is strictly larger: $\tfrac{x_1+x_2}{2}$ and $\tfrac{t+x_2}{2}$ both lie in $(x_1,x_2)$, which is inside $S$ because $S$ is an interval, and $F$ is strictly increasing there. So she gains, a contradiction. The same holds on the right. With four candidates and, by Step 1, at least two positions, the profile is $[L,L,R,R]$ with $L<R$.

\emph{Step 3: both local moves bind.} Let $M=\tfrac{L+R}{2}$ and $q=F(M)$; $M$ is interior to $S$, so $0<q<1$. By Lemma~\ref{lem:extremes} the two left candidates share the votes for of the voters left of $M$ and the votes against of the voters right of $M$, so each earns $v_L=\tfrac12\bigl[q-c(1-q)\bigr]$; likewise each right candidate earns $v_R=\tfrac12\bigl[(1-q)-cq\bigr]$. A left candidate who moves to $L+\varepsilon$ is interior, takes no votes against, and takes the voters between $L+\tfrac\varepsilon2$ and $\tfrac{L+\varepsilon+R}{2}$; in the limit she earns $q-F(L)$. If $L$ were the lower end of $S$ then $F(L)=0$, and equilibrium would need $q\le v_L$, that is $q\le-c(1-q)\le0$, which is false. So $L$ is interior to $S$, and she can also move to $L-\varepsilon$, where she is alone and leftmost and earns in the limit $F(L)-c(1-q)$. Both limits are at most $v_L$, and they sum to $q-c(1-q)=2v_L$. Hence
\[
q-F(L)\;=\;v_L\;=\;F(L)-c(1-q).
\]
In the same way $R$ is interior to $S$ and $F(R)-q=v_R=1-F(R)-cq$.

\emph{Step 4: the two pairs earn the same.} A left candidate who moves to $R+\varepsilon$ is alone and rightmost, and $L$ is still occupied. She takes the voters right of $R+\tfrac\varepsilon2$ and the votes against of those left of $\tfrac{L+R+\varepsilon}{2}$, and earns in the limit $1-F(R)-cq$, which is $v_R$ by Step 3. Hence $v_L\ge v_R$. By the mirror argument $v_R\ge v_L$. So $v_L=v_R$, that is $q-c(1-q)=(1-q)-cq$, or $(1+c)(2q-1)=0$, and $q=\tfrac12$.

\emph{Step 5.} With $q=\tfrac12$ we get $v_L=v_R=\tfrac{1-c}{4}$, and Step 3 gives $F(L)=q-v_L=\tfrac{1+c}{4}$ and $F(R)=q+v_R=\tfrac{3-c}{4}$. Since $F(M)=\tfrac12$ and $F$ is strictly increasing on $S$, $M=Q(\tfrac12)$. \qed

Step 1 is implied by Theorem~3 of \textcite{Cox1987-kj}, and Step 2 by Lemma~3 of the same paper for an electorate on a bounded interval. Steps 2 to 4 follow the arguments of \textcite{Eaton1975-qa} for plurality and of \textcite[Lemmas~A.1--A.3]{Cahan2018-vb} for a uniform electorate; at $c=0$ they are the steps of \textcite[Proposition~7]{Fournier2019-ki}.

The steps of the proof are those of \textcite{Eaton1975-qa} for plurality and of \textcite[Lemmas~A.1--A.3 and Corollary~4.7]{Cahan2018-vb} for a uniform electorate (\S\ref{sec:lit}). Stated as quantiles, they go through for any electorate and any weight below par. What changes is the third condition in \eqref{eq:pin}. Under uniformity or symmetry it holds by itself; in general it is a restriction, taken up in Remark~\ref{rem:asym}. For plurality the theorem, third condition included, follows from a remark of \textcite[p.~161]{Hermsen1992-bs} and is Proposition~7 of \textcite{Fournier2019-ki}.

\subsection*{Proof of Lemma~\ref{lem:binding}}
We prove the statement without symmetry; the symmetric one is the case $L=-a$, $R=a$. Let $L=Q(\tfrac{1+c}{4})$ and $R=Q(\tfrac{3-c}{4})$, suppose $M=\tfrac{L+R}{2}=Q(\tfrac12)$, and consider the profile $[L,L,R,R]$. By Lemma~\ref{lem:extremes} each candidate earns $v^\star=\tfrac12\bigl[\tfrac12-\tfrac c2\bigr]=\tfrac{1-c}{4}$, which equals both $F(M)-F(L)$ and $F(R)-F(M)$. Take any candidate; after she leaves her position, $L$ and $R$ are both still occupied. \emph{Between the pairs.} At $t\in(L,R)$ she is interior, so she takes no votes against, and her votes for are the voters between the midpoints $\tfrac{t+L}{2}$ and $\tfrac{t+R}{2}$. She earns $F(\tfrac{t+R}{2})-F(\tfrac{t+L}{2})$, which is \eqref{eq:window} in the symmetric case. \emph{Left of $L$.} At $t<L$ she is alone and leftmost and earns $F(\tfrac{t+L}{2})-c\,\bigl[1-F(\tfrac{t+R}{2})\bigr]$. This is non-decreasing in $t$ and tends to $F(L)-c\bigl(1-F(M)\bigr)=\tfrac{1+c}{4}-\tfrac c2=v^\star$ as $t\to L$, so it never exceeds $v^\star$. \emph{Right of $R$.} In the same way she earns at most $1-F(R)-cF(M)=v^\star$. \emph{Joining the other pair.} Three candidates then share votes for $\tfrac12$ and votes against $\tfrac12$, and each earns $\tfrac{1-c}{6}\le v^\star$. \emph{Returning to her own position} is staying. So a move pays if and only if it is to some $t\in(L,R)$ at which the window exceeds $v^\star$. \qed

\subsection*{Proof of Corollary~\ref{cor:existence} and Remark~\ref{rem:asym}}
By Theorem~\ref{thm:quantile} the only possible equilibrium is the pinned profile, and its positions must be equidistant from the median. By Lemma~\ref{lem:binding} the pinned profile with that property is an equilibrium iff the window inequality holds. The quantiles are unique, so the equilibrium is unique up to the labeling of candidates. For the remark, write $M=Q(\tfrac12)$, $s=\tfrac{1-c}{4}\in(0,\tfrac14]$ and $u(s)=Q(\tfrac12+s)-M$. The condition $Q(\tfrac12-s)=M-u(s)$ says that $F(M+u)+F(M-u)=1$ at $u=u(s)$. It holds for every $s\in(0,\tfrac14]$ iff $F(M+u)+F(M-u)=1$ for all $u$ between $0$ and $Q(\tfrac34)-M$, which, on differentiating, holds iff $f(M+u)=f(M-u)$ on that range.

For the two further facts, write $\delta(s)=Q(\tfrac12+s)+Q(\tfrac12-s)-2M$. Differentiating $F(Q(p))=p$ gives $Q'(p)=1/f(Q(p))$, and, where $f$ is differentiable at $Q(p)$, $Q''(p)=-f'(Q(p))/f(Q(p))^3$. If $f$ is differentiable at $M$, then $Q$ is twice differentiable at $\tfrac12$, and Taylor's theorem with the Peano remainder gives $Q(\tfrac12\pm s)=M\pm Q'(\tfrac12)\,s+\tfrac12Q''(\tfrac12)\,s^2+o(s^2)$. Adding the two, the first-order terms cancel, and $\delta(s)=Q''(\tfrac12)\,s^2+o(s^2)=-\tfrac{f'(M)}{f(M)^3}\,s^2+o(s^2)$. If $f'(M)\neq0$, then $\delta(s)\neq0$ for every small enough $s>0$, that is, for every $c<1$ close enough to $1$. If $f$ is analytic on an open interval containing $[Q(\tfrac14),Q(\tfrac34)]$, then so is $F$, and since $F'=f>0$ there, $Q$ is analytic on an open interval containing $[\tfrac14,\tfrac34]$ by the analytic inverse function theorem. So $\delta$ is analytic on an open interval containing $[0,\tfrac14]$. If it is not identically zero it has finitely many zeros in $[0,\tfrac14]$, and by the first part it is identically zero only when the density is symmetric between the quartiles. \qed

\subsection*{Proof of Theorem~\ref{thm:massbalance}}
Here $F$ is symmetric with median $0$, so $F(0)=\tfrac12$, $f$ is even, and the pinned profile is $[-a,-a,a,a]$. Evaluating \eqref{eq:window} at the center, $W(0)=F(\tfrac a2)-F(-\tfrac a2)=2F(\tfrac a2)-1$, so the gain from moving there is
\[
g(a)=W(0)-\bigl(F(a)-\tfrac12\bigr)=2F\!\bigl(\tfrac{a}{2}\bigr)-F(a)-\tfrac12 .
\]
Writing $A=\int_0^{a/2}f=F(a/2)-\tfrac12$ and $B=\int_{a/2}^a f=F(a)-F(a/2)$, one has $g(a)=2(\tfrac12+A)-(\tfrac12+A+B)-\tfrac12=A-B=\int_0^{a/2}f-\int_{a/2}^a f$.

Symmetry of $F$ gives $W(-t)=W(t)$, so it suffices to take $t\in[0,a)$. There $W$ is continuously differentiable with $W'(t)=\tfrac12\bigl[f(\tfrac{t+a}{2})-f(\tfrac{t-a}{2})\bigr]=\tfrac12\bigl[f(\tfrac a2+\tfrac t2)-f(\tfrac a2-\tfrac t2)\bigr]$, using that $f$ is even, and $W(t)\to F(a)-F(0)=F(a)-\tfrac12$ as $t\to a$.

\emph{(i)} Lemma~\ref{lem:binding} at $t=0$ requires $W(0)\le F(a)-\tfrac12$, which is $g(a)\le0$. If $f(a)<f(0)$, then $W'(t)<0$ for $t$ close to $a$, so $W(t)>F(a)-\tfrac12$ there and the profile is not an equilibrium. Hence $f(a)\ge f(0)$.

\emph{(ii)} Under the sign condition $W'$ does not change sign on $[0,a)$, so $W$ is monotone there. If the sign is non-negative, $W$ is non-decreasing, so $W(t)\le F(a)-\tfrac12$ throughout: the profile is an equilibrium, and $g(a)\le0$. If the sign is non-positive, $W$ is non-increasing, so $W(0)\ge F(a)-\tfrac12$, with equality only if $W$ is constant on $[0,a)$, that is, only if $f(\tfrac a2+s)=f(\tfrac a2-s)$ for every $s$; the profile is then an equilibrium iff that equality holds, which is again $g(a)\le0$. In both cases the profile is an equilibrium iff $g(a)\le0$ iff $f(\tfrac a2+s)\ge f(\tfrac a2-s)$ for every $s\in[0,\tfrac a2]$. If $f$ is monotone on $[0,a]$ the sign condition holds because $\tfrac a2+s\ge\tfrac a2-s$ with both points in $[0,a]$.

\emph{(iii)} Example~\ref{ex:nonmonotone}, in its smoothed form (Appendix~\ref{secA:numerical}), satisfies \eqref{eq:mb} and violates the condition of Lemma~\ref{lem:binding}. \qed

\subsection*{Proof of Corollary~\ref{cor:curv}}
\emph{(a)} This is the case $m=4$ of Proposition~\ref{prop:general}(b); the direct argument is as follows. By Theorem~\ref{thm:quantile} only the pinned profile can be an equilibrium, and only if its positions $L<R$ are equidistant from the median $M$. Suppose they are. By Lemma~\ref{lem:binding} the window $W(t)=F(\tfrac{t+R}{2})-F(\tfrac{t+L}{2})$ must be at most $\tfrac{1-c}{4}$ on $(L,R)$. As $t\to L$, $W(t)\to F(M)-F(L)=\tfrac{1-c}{4}$ and $W'(t)\to\tfrac12[f(M)-f(L)]$; as $t\to R$, $W(t)\to F(R)-F(M)=\tfrac{1-c}{4}$ and $W'(t)\to\tfrac12[f(R)-f(M)]$. So the inequality requires $f(L)\ge f(M)$ and $f(R)\ge f(M)$. Let $\mu$ be the mode. If $M\le\mu$ then $L<M\le\mu$ and $f(L)<f(M)$. If $M>\mu$ then $\mu<M<R$ and $f(R)<f(M)$. Either way the inequality fails, so there is no equilibrium. \emph{(b)} For every $c\in[0,1)$ we have $a(c)\le Q(\tfrac34)$, so $f$ is non-decreasing on $[0,a]$, the sign condition holds with $f(\tfrac a2+s)\ge f(\tfrac a2-s)$, and Theorem~\ref{thm:massbalance}(ii) gives an equilibrium; Theorem~\ref{thm:quantile} gives uniqueness. For the uniform electorate $f$ is constant on $[-a,a]$, so $W(t)=a\,f(0)=F(a)-\tfrac12$ for every $t\in(-a,a)$. \qed

\subsection*{The expansion \eqref{eq:curv} and Remark~\ref{rem:limit}}
By \eqref{eq:gain}, $g(a)=\int_0^{a/2}\bigl[f(\tfrac a2-s)-f(\tfrac a2+s)\bigr]\,ds$. If $f$ is even and twice continuously differentiable near $0$, then $f(x)=f(0)+\tfrac12f''(0)x^2+o(x^2)$, the integrand is $-f''(0)\,a\,s+o(a^2)$ uniformly in $s$, and $g(a)=-\tfrac18f''(0)\,a^3+o(a^3)$. If $f$ has four derivatives at $0$, then $F(x)=\tfrac12+f(0)x+\tfrac{f''(0)}{6}x^3+\tfrac{f^{(4)}(0)}{120}x^5+\cdots$, and substituting into $g(a)=2F(\tfrac a2)-F(a)-\tfrac12$ gives the second term of \eqref{eq:curv}, with coefficient $\tfrac{1}{1920}-\tfrac{1}{120}=-\tfrac{1}{128}$. If $f''(0)>0$ then $f'(x)=f''(0)x+o(x)>0$ for small $x>0$, so $f$ is increasing on $[0,a]$ for small $a$, and Theorem~\ref{thm:massbalance}(ii) gives an equilibrium at every $c$ close enough to $1$. If $f''(0)<0$ then $g(a)>0$ for small $a$, and Theorem~\ref{thm:massbalance}(i) excludes one. The density proportional to $e^{-x^4}$ has $f''(0)=0$ and is strictly single-peaked, so Corollary~\ref{cor:curv}(a) applies to it. \qed

\subsection*{Proof of Proposition~\ref{prop:general}}
Take a profile whose occupied positions $z_1<\dots<z_k$ hold $n_1,\dots,n_k\ge1$ candidates, and suppose it is an equilibrium. By Remark~\ref{rem:noconv}, $k\ge2$. Write $\ell=\tfrac{z_1+z_2}{2}$ and $D=1-F(\tfrac{z_1+z_k}{2})$. By Lemma~\ref{lem:extremes}, the candidates at $z_1$ are nearest for the voters left of $\ell$ and furthest for those right of $\tfrac{z_1+z_k}{2}$, so each earns $T/n_1$, where $T=F(\ell)-cD$. Below, the payoff of a step means its limit as the step shrinks to zero; $F$ is continuous, so an equilibrium bounds these limits as well.

\emph{$n_1\ge2$.} If $n_1=1$, the candidate at $z_1$ who moves to $t\in(z_1,z_2)$ remains alone and leftmost. Her votes for rise strictly, from $F(\ell)$ to $F(\tfrac{t+z_2}{2})$, because $f>0$ on the interior of $S$, and her votes against fall weakly, from $D$ to $1-F(\tfrac{t+z_k}{2})$. She gains.

\emph{Two steps.} Let $n_1\ge2$. A candidate at $z_1$ who steps to $z_1+\varepsilon$, with $0<\varepsilon<z_2-z_1$, leaves another behind, so she stands strictly between the extremes and receives no votes against (Lemma~\ref{lem:extremes}). She earns $F(\ell+\tfrac\varepsilon2)-F(z_1+\tfrac\varepsilon2)$, which tends to $T_{\mathrm{in}}=F(\ell)-F(z_1)$. If $z_1$ is interior to $S$, a candidate who steps to $z_1-\varepsilon$ is alone and leftmost, and earns $F(z_1-\tfrac\varepsilon2)-c\bigl[1-F(\tfrac{z_1-\varepsilon+z_k}{2})\bigr]$, which tends to $T_{\mathrm{out}}=F(z_1)-cD$. So $T_{\mathrm{in}}+T_{\mathrm{out}}=T$, and $T_{\mathrm{in}}>0$ because $(z_1,\ell)$ lies in the interior of $S$.

\emph{$z_1$ is interior to $S$.} If $z_1$ is the lower end of $S$, then $F(z_1)=0$, so $T_{\mathrm{in}}=F(\ell)$, while $T\le F(\ell)$. Then $T/n_1\le F(\ell)/2<T_{\mathrm{in}}$, and the inward step pays.

\emph{$n_1=2$.} Equilibrium requires $T_{\mathrm{in}}\le T/n_1$ and $T_{\mathrm{out}}\le T/n_1$. Adding the two, $T\le 2T/n_1$. If $n_1\ge3$ this gives $T\le0$, while the first bound gives $T\ge n_1T_{\mathrm{in}}>0$. So $n_1=2$, and then both bounds hold with equality: $T_{\mathrm{in}}=T_{\mathrm{out}}=T/2$. Written out, $T_{\mathrm{in}}=T_{\mathrm{out}}$ is $F(\ell)-F(z_1)=F(z_1)-cD$. Since $\ell=b_1$ and $D=1-F(\bar z)$, this is the first identity of \eqref{eq:outer}.

\emph{The density condition.} Staying earns $T/2=T_{\mathrm{in}}$, so for every small $\varepsilon>0$ the inward step requires $F(\ell+\tfrac\varepsilon2)-F(\ell)\le F(z_1+\tfrac\varepsilon2)-F(z_1)$. Dividing by $\varepsilon/2$ and letting $\varepsilon\to0$, with $f$ continuous at the interior points $z_1$ and $\ell$, gives $f(\ell)\le f(z_1)$.

The same argument at $z_k$, with $r=\tfrac{z_{k-1}+z_k}{2}=b_{k-1}$, gives $n_k=2$, $z_k$ interior to $S$, $f(r)\le f(z_k)$ and $F(z_k)-F(r)=1-F(z_k)-cF(\bar z)$, which is the second identity of \eqref{eq:outer}. This proves~(a); three candidates cannot form two pairs.

\emph{(b)} Let $\mu$ be the mode. If $\mu\ge\ell$, then $f$ is strictly increasing on $[z_1,\ell]$ and $f(z_1)<f(\ell)$, contradicting~(a); so $\mu<\ell$. Likewise $\mu>r$. But $z_1\le z_{k-1}$ and $z_2\le z_k$, so $\ell\le r$, a contradiction. \qed

The steps for $n_1$ and for the interior follow \textcite[Lemmas~A.1 and~A.4]{Cahan2018-vb} for a uniform electorate, and the density condition follows condition (3.iv) of \textcite{Eaton1975-qa}. For plurality, $n_1=2$ and the equal split of the pair's market are Lemma~1(b) and~(c) of \textcite{Cox1987-kj}, and $n_1\ge2$ for any scoring rule is Lemma~3 of the same paper. For plurality they are also Corollaries~2 and~3 of \textcite{Hermsen1992-bs}, and the density condition is their Corollary~5.

\subsection*{Proof of Proposition~\ref{prop:interior}}
Let the profile be an equilibrium, and let $z=z_j$ with $1<j<k$ hold $n\ge1$ candidates. Write $A_L=F(z)-F(b_{j-1})$ and $A_R=F(b_j)-F(z)$; both are positive, because $f>0$ on the interior of $S$. The positions $z_1$ and $z_k$ stay occupied whatever a candidate at $z$ does, so by Lemma~\ref{lem:extremes} she receives no votes against at $z$ or at any point of $(z_1,z_k)$. At $z$ each candidate earns $(A_L+A_R)/n$. As before, the payoff of a step means its limit as the step shrinks to zero.

\emph{(a)} The outermost positions hold two candidates each (Proposition~\ref{prop:general}(a)). Let $n\ge2$. A candidate who steps to $z+\varepsilon$, with $0<\varepsilon<z_{j+1}-z$, leaves another at $z$ and takes the voters between $z+\tfrac\varepsilon2$ and $b_j+\tfrac\varepsilon2$, a mass that tends to $A_R$. One who steps to $z-\varepsilon$ earns in the limit $A_L$. Equilibrium requires $A_R\le(A_L+A_R)/n$ and $A_L\le(A_L+A_R)/n$. Adding the two gives $n\le2$.

\emph{(b)} Let $n=2$. The two bounds of (a) then hold with equality, so $A_L=A_R$, and staying earns $A_R$. For every small $\varepsilon>0$ the step to the right requires $F(b_j+\tfrac\varepsilon2)-F(z+\tfrac\varepsilon2)\le F(b_j)-F(z)$, that is, $F(b_j+\tfrac\varepsilon2)-F(b_j)\le F(z+\tfrac\varepsilon2)-F(z)$. Dividing by $\varepsilon/2$ and letting $\varepsilon\to0$, with $f$ continuous at the interior points $b_j$ and $z$, gives $f(b_j)\le f(z)$. The step to the left earns $F(z-\tfrac\varepsilon2)-F(b_{j-1}-\tfrac\varepsilon2)$, which must be at most $A_L=F(z)-F(b_{j-1})$, and the same limit gives $f(b_{j-1})\le f(z)$.

\emph{(c)} Let $n=1$. At $z+\varepsilon$, for $|\varepsilon|$ small, the candidate earns $G(\varepsilon)=F(b_j+\tfrac\varepsilon2)-F(b_{j-1}+\tfrac\varepsilon2)$. $G$ is continuously differentiable near $0$ and has a local maximum there, so $G'(0)=\tfrac12\bigl[f(b_j)-f(b_{j-1})\bigr]=0$. \qed

At $c=0$, (a) is Corollary~1 of \textcite{Hermsen1992-bs}, (b) their Corollaries~2 and~5, and (c) their Corollary~6. Hermsen and Verbeek assume a continuously differentiable density throughout (their Assumption~2).

\subsection*{Proof of Theorem~\ref{thm:peaks}}
Let $e_0<e_1<\dots<e_r$ be the ends of $S$ and the points between them at which $f$ changes direction, so that $f$ is strictly monotone on each $(e_{i-1},e_i)$ and the directions alternate. If an end of $S$ is infinite, $f$ increases from it (the lower end) or decreases toward it (the upper end), because a positive integrable function cannot be decreasing on an interval that is unbounded below or increasing on one that is unbounded above. Take an equilibrium with occupied positions $z_1<\dots<z_k$ and boundaries $b_1<\dots<b_{k-1}$. Let $I_1$ be the part of the closure of $S$ to the left of $b_1$, let $I_j=(b_{j-1},b_j)$ for $1<j<k$, and let $I_k$ be the part of the closure of $S$ to the right of $b_{k-1}$. These sets are disjoint, $z_j\in I_j$, and no boundary $b_j$ is an end of $S$.

\emph{Step 1: the set $I_j$ of a pair contains a peak.} Let $z_j$ with $1<j<k$ hold two candidates, and suppose $I_j$ contains no peak. Every point of $I_j$ at which $f$ changes direction is then a valley. Two valleys would have a peak between them, so there is at most one. Hence $f$ is strictly monotone on $[b_{j-1},b_j]$, or strictly decreasing and then strictly increasing. In both cases $f(z_j)$ is below $f(b_{j-1})$ or below $f(b_j)$, which contradicts Proposition~\ref{prop:interior}(b). For the pair at $z_1$, suppose $I_1$ contains no peak. The lower end of $S$ is then not a peak, so $f$ increases from it, and it cannot change direction before $b_1$, because the first change after an increase is a peak. So $f$ is strictly increasing up to $b_1$ and $f(z_1)<f(b_1)$, which contradicts Proposition~\ref{prop:general}(a). The pair at $z_k$ is the mirror image.

\emph{Step 2: for a lone candidate at $z_j$, either $I_j$ contains a peak or $b_{j-1}$ and $b_j$ are both peaks.} A lone candidate stands at a position with $1<j<k$. Suppose $I_j$ contains no peak. As in Step~1, $f$ is strictly monotone on $[b_{j-1},b_j]$ or falls and then rises. The first is excluded by Proposition~\ref{prop:interior}(c), which requires $f(b_{j-1})=f(b_j)$. So $f$ is strictly decreasing just to the right of $b_{j-1}$ and strictly increasing just to the left of $b_j$. Suppose $b_j$ is not a peak. A change of direction at $b_j$ would be from increasing to decreasing, which is a peak, so there is none, and $f$ is strictly increasing on a neighborhood of $b_j$. With $G$ as in the proof of Proposition~\ref{prop:interior}(c), for small $\varepsilon>0$
\[
  G'(\varepsilon)\;=\;\tfrac12\bigl[f(b_j+\tfrac\varepsilon2)-f(b_{j-1}+\tfrac\varepsilon2)\bigr]\;>\;\tfrac12\bigl[f(b_j)-f(b_{j-1})\bigr]\;=\;0,
\]
so $G(\varepsilon)>G(0)$ and a small step to the right pays. If $b_{j-1}$ is not a peak, the mirror argument shows that a small step to the left pays. In an equilibrium both are therefore peaks.

\emph{Step 3: counting.} Give each peak two places. A pair takes both places of a peak in its own $I_j$. A lone candidate with a peak in her $I_j$ takes one place of it. A lone candidate without one takes one place of the peak at $b_{j-1}$. A peak inside some $I_j$ is used only by the candidates at $z_j$, who number at most two. A peak at a boundary $b_i$ lies in no $I_j$ and is used only by a lone candidate at $z_{i+1}$. No peak is used more than twice, so $m\le2n$. \qed

For plurality, \textcite{Hermsen1992-bs} show that a density that is not uniform has an equilibrium for at most finitely many numbers of parties (their Theorem~2), and note that it needs at least as many modes as there are occupied positions between the outermost.

\subsection*{Exact conditions for any number of candidates}
Keep the notation of \S\ref{subsec:anym} and let $n_j$ be the number of candidates at $z_j$. Write $q=F(\bar z)$, and for the voters between a position and the boundary on either side of it
\[
  A^R_j=F(b_j)-F(z_j)\quad(1\le j<k),\qquad A^L_j=F(z_j)-F(b_{j-1})\quad(1<j\le k).
\]
For $t$ in a gap $(z_i,z_{i+1})$ let
\[
  W_i(t)=F\bigl(\tfrac{t+z_{i+1}}{2}\bigr)-F\bigl(\tfrac{z_i+t}{2}\bigr),
\]
the voters nearer to $t$ than to $z_i$ or $z_{i+1}$. For a lone candidate at $z_j$ and $t\in(z_{j-1},z_{j+1})$ let
\[
  W^{(j)}(t)=F\bigl(\tfrac{t+z_{j+1}}{2}\bigr)-F\bigl(\tfrac{z_{j-1}+t}{2}\bigr),
\]
the voters nearer to $t$ than to $z_{j-1}$ or $z_{j+1}$. Her payoff is $v_j=A^L_j+A^R_j=W^{(j)}(z_j)$. As before, the payoff of a step means its limit as the step shrinks to zero.

\begin{proposition}[Exact conditions]\label{prop:exact}
Let $m\ge3$ and $c\in[0,1)$. A profile is an equilibrium if and only if
\begin{enumerate}
  \item[(a)] $n_1=n_k=2$, $n_j\le2$ for every $j$, and $A^R_1=F(z_1)-c(1-q)=A^L_k=1-F(z_k)-cq$; call this value $v$;
  \item[(b)] $A^L_j=A^R_j=v$ at every position $z_j$, $1<j<k$, that holds two candidates;
  \item[(c)] $v_j\ge v$ for every lone candidate;
  \item[(d)] $W_i(t)\le v$ for every gap $(z_i,z_{i+1})$ and every $t$ in it;
  \item[(e)] $W^{(j)}(t)\le v_j$ for every lone candidate and every $t\in(z_{j-1},z_{j+1})$.
\end{enumerate}
\end{proposition}

\noindent\emph{Proof.} \emph{Necessity.} Let the profile be an equilibrium. By Propositions~\ref{prop:general}(a) and~\ref{prop:interior}(a), $n_1=n_k=2$ and $n_j\le2$. In the proof of Proposition~\ref{prop:general} each candidate at $z_1$ earns $T/2=T_{\mathrm{in}}=T_{\mathrm{out}}$, that is, $v_1=A^R_1=F(z_1)-c(1-q)$, and each candidate at $z_k$ earns $v_k=A^L_k=1-F(z_k)-cq$.

\emph{The outer pairs earn the same.} A candidate at $z_1$ who moves to $z_k+\varepsilon$ is alone and rightmost, and $z_1$ is still occupied. She is nearest for the voters to the right of $z_k+\tfrac\varepsilon2$ and furthest for those to the left of $\tfrac{z_1+z_k+\varepsilon}{2}$, so she earns $1-F(z_k)-cq=v_k$. Hence $v_1\ge v_k$, and the mirror move gives $v_k\ge v_1$. This is (a), with $v=v_1=v_k$.

\emph{No candidate earns less than $v$.} A candidate who moves to $z_1-\varepsilon$ is alone and leftmost, and $z_1$ and $z_k$ are still occupied, because each holds two candidates. She earns $F(z_1)-c(1-q)=v$.

\emph{No half-market exceeds $v$.} A candidate at $z_1$ who moves to $z_j+\varepsilon$, $j<k$, leaves her partner at $z_1$, so she stands strictly between the outermost positions and receives no votes against. She is nearest for the voters between $z_j+\tfrac\varepsilon2$ and $b_j+\tfrac\varepsilon2$ and earns $A^R_j$. At $z_j-\varepsilon$, $j>1$, she earns $A^L_j$. So $A^R_j\le v$ for $j<k$ and $A^L_j\le v$ for $j>1$.

\emph{(b) and (c).} A candidate at a position $z_j$, $1<j<k$, that holds two earns $A^L_j=A^R_j$ (Proposition~\ref{prop:interior}(b) and its proof), which is at least $v$ and at most $v$ by the last two steps. A lone candidate earns $v_j\ge v$.

\emph{(d) and (e).} A candidate at $z_1$ who moves to $t$ in a gap $(z_i,z_{i+1})$ leaves her partner behind, receives no votes against and earns $W_i(t)$. A lone candidate who moves from $z_j$ to another point $t$ of $(z_{j-1},z_{j+1})$ receives no votes against, because $z_1$ and $z_k$ stay occupied, and earns $W^{(j)}(t)$.

\emph{Sufficiency.} Let (a) to (e) hold. Letting $t\to z_i$ and $t\to z_{i+1}$ in (d) gives $A^R_i\le v$ and $A^L_{i+1}\le v$ for every gap.

Take a candidate at a position that holds two. She earns $v$, by (a) or (b), and the position stays occupied when she leaves. At $t$ in a gap she earns $W_i(t)\le v$. At $t<z_1$ she is alone and leftmost and earns $F\bigl(\tfrac{t+z_1}{2}\bigr)-c\bigl[1-F\bigl(\tfrac{t+z_k}{2}\bigr)\bigr]$, which is non-decreasing in $t$ and tends to $F(z_1)-c(1-q)=v$ as $t\to z_1$. The same holds for $t>z_k$. If she joins a position $z_i$ with $1<i<k$, she earns $(A^L_i+A^R_i)/(n_i+1)$, which is at most the larger of $A^L_i$ and $A^R_i$, so at most $v$. If she joins an outermost position other than her own, three candidates share $2v$ and she earns $\tfrac23v$.

Take a lone candidate at $z_j$. She earns $v_j\ge v$, and her position is vacated when she leaves. At $t\in(z_{j-1},z_{j+1})$ she earns $W^{(j)}(t)\le v_j$. At $t$ in any other gap she earns $W_i(t)\le v$, and outside $[z_1,z_k]$ at most $v$, as above. If she joins a position that is not next to hers she earns at most $v$, as above. If she joins $z_{j-1}$, the voters on its right now number $F\bigl(\tfrac{z_{j-1}+z_{j+1}}{2}\bigr)-F(z_{j-1})$, the limit of $W^{(j)}(t)$ as $t\to z_{j-1}$, which is at most $v_j$. If $z_{j-1}$ lies strictly between the outermost positions, the voters on its left number $A^L_{j-1}\le v$, and she earns at most the larger of the two sides, so at most $v_j$. If $z_{j-1}=z_1$, the three candidates there share at most $v+v_j$, and she earns at most $(v+v_j)/3\le v_j$. The same holds for $z_{j+1}$. \qed

\smallskip\noindent
\emph{Plurality.} At $c=0$ the proposition is Theorem~1 of \textcite{Hermsen1992-bs} in other terms. Their first condition says that $W_i(t)$, $F(z_1)$ and $1-F(z_k)$ are at most the payoff of every candidate; it contains (c) and (d). Their second condition is (e). Conditions (a) and (b) are their Corollaries~1 to~4. For the uniform electorate, \textcite{Selten1979-tc} gives necessary and sufficient conditions in terms of lengths, with proof.

\smallskip\noindent
\emph{Condition (c).} For a lone candidate next to a position that holds two, (c) follows from the other conditions: with such a position at $z_{j-1}$, (e) gives $v_j\ge F\bigl(\tfrac{z_{j-1}+z_{j+1}}{2}\bigr)-F(z_{j-1})>F(b_{j-1})-F(z_{j-1})=v$. Inside a run of three or more lone candidates it does not. On the uniform electorate, take two pairs with three lone candidates between them, with $v$ voters on each side of a pair and $w\le v$ on each side of the middle candidate. Conditions (a), (b), (d) and (e) hold. The middle candidate earns $2w$, and when $w<v/2$ she gains $v-2w$ by moving next to a pair.

\subsection*{Proof of Proposition~\ref{prop:halving}}
Let the profile be an equilibrium, so that (a) to (e) of Proposition~\ref{prop:exact} hold. By (a) the candidates of the outer pairs earn the same amount $v$, and by the proof of that proposition no candidate earns less and no half-market exceeds $v$. Each voter casts one vote for and one vote against, so the payoffs add up to $1-c$, and $m\,v\le1-c$.

\emph{Halving.} Let $z_j$ hold one candidate. Write $m_j=\tfrac{z_{j-1}+z_{j+1}}{2}$, $E^-_j=F(m_j)-F(z_{j-1})$ and $E^+_j=F(z_{j+1})-F(m_j)$, the limits of $W^{(j)}(t)$ as $t\to z_{j-1}$ and as $t\to z_{j+1}$. By (e), $E^-_j\le v_j$ and $E^+_j\le v_j$. Their sum is $F(z_{j+1})-F(z_{j-1})=A^R_{j-1}+v_j+A^L_{j+1}$, so
\begin{equation}\label{eq:star}
  A^R_{j-1}+A^L_{j+1}\;\le\;A^L_j+A^R_j .
\end{equation}
The outermost positions hold two candidates each, so the lone candidates form runs $z_{p+1},\dots,z_{p+r}$ with two candidates at $z_p$ and two at $z_{p+r+1}$. Add \eqref{eq:star} over a run. The terms $A^R_{p+1},\dots,A^R_{p+r-1}$ and $A^L_{p+2},\dots,A^L_{p+r}$ appear on both sides, and what is left is $A^R_p+A^L_{p+r+1}\le A^L_{p+1}+A^R_{p+r}$. The left side is $2v$ by (a) and (b), and the right side is at most $2v$. So $A^L_{p+1}=A^R_{p+r}=v$, and \eqref{eq:star} holds with equality for every candidate of the run. Since $A^L_{p+1}=A^R_p$, equality at $j=p+1$ gives $A^L_{p+2}=A^R_{p+1}$, and so on along the run: $A^L_{i+1}=A^R_i$ for every gap of the run. A gap between two positions that hold two candidates each has $v$ voters on each half. Hence $F(b_i)-F(z_i)=F(z_{i+1})-F(b_i)$ for every $i$.

\emph{A lone candidate between two pairs.} Here $r=1$, so $v_j=A^L_j+A^R_j=2v$. Equality in \eqref{eq:star} gives $E^-_j+E^+_j=2v_j$, so $E^-_j=v_j=2v$. Also $F(z_j)-F(z_{j-1})=A^R_{j-1}+A^L_j=2v$. Hence $F(m_j)=F(z_j)$, and $m_j=z_j$, because $F$ is strictly increasing on $(z_1,z_k)$, which lies in the interior of $S$. \qed

For plurality, two cases of the halving are in \textcite{Fournier2019-ki}: the gap between an outer pair and a neighboring pair, as a step in the proof of Proposition~6, and the single gap of four firms, as the midpoint condition of Proposition~7. \textcite[p.~161]{Hermsen1992-bs} note it for every gap of a profile in which all positions hold pairs. On the uniform market, \textcite[p.~181]{Lerner1937-yf} observe that a lone producer sells twice as much as a paired one.

\subsection*{Proof of Corollary~\ref{cor:width}}
The two candidates at $z_1$ share the votes for of the voters left of $b_1$ and, by Lemma~\ref{lem:extremes}, the votes against of the voters right of $\bar z$. So $v=\tfrac12\bigl\{F(b_1)-c\,[1-F(\bar z)]\bigr\}$, and by \eqref{eq:outer} this is $F(b_1)-F(z_1)$. Substituting $F(b_1)=F(z_1)+v$ into \eqref{eq:outer} gives $F(z_1)=v+c\,[1-F(\bar z)]$. The same argument at $z_k$ gives $1-F(z_k)=v+c\,F(\bar z)$, and subtracting both from $1$ gives $F(z_k)-F(z_1)=1-c-2v$. By Proposition~\ref{prop:halving} no candidate earns less than $v$ and the payoffs add up to $1-c$, so $v\le(1-c)/m$, with equality exactly when every candidate earns $(1-c)/m$. For the bound on the right, a candidate at $z_j$, $1<j<k$, receives no votes against (Lemma~\ref{lem:extremes}) and earns $(A^L_j+A^R_j)/n_j$. By the proof of Proposition~\ref{prop:exact}, no half-market exceeds $v$ and $n_j\le2$, so she earns at most $2v$ if she stands alone and exactly $v$ if she has a partner. The four candidates of the outer pairs earn $v$ each. Adding up, $1-c\le4v+2(m-4)v=2(m-2)v$, with equality exactly when every candidate between the outermost positions stands alone and earns $2v$. Hence $F(z_k)-F(z_1)=1-c-2v\le(1-c)(m-3)/(m-2)$. \textcite[p.~270]{Selten1979-tc} uses the same count for the uniform electorate at $c=0$. \qed

\subsection*{Proof of Theorem~\ref{thm:five}}
\emph{The profile.} By Propositions~\ref{prop:general}(a) and~\ref{prop:interior}(a), an equilibrium with five candidates has $k=3$, with two candidates at $z_1$, one at $z_2$ and two at $z_3$. By Proposition~\ref{prop:halving}, $v_2=2v$, each half of each gap holds $v$ voters, and $z_2=\tfrac{z_1+z_3}{2}=\bar z$. The payoffs add up to $1-c$, so $4v+2v=1-c$ and $v=\tfrac{1-c}{6}$. By (a) of Proposition~\ref{prop:exact}, $F(z_1)=v+c(1-q)$, and $q=F(\bar z)=F(z_2)=F(z_1)+2v=3v+c(1-q)$. So $q(1+c)=\tfrac{1-c}{2}+c$ and $q=\tfrac12$: the lone candidate stands at the median. Then $F(z_1)=\tfrac{1-c}{6}+\tfrac c2=\tfrac{1+2c}{6}$ and $F(z_3)=F(z_1)+4v=\tfrac{5-2c}{6}$, which is \eqref{eq:pin5}. The three positions are quantiles, so there is at most one equilibrium up to labeling.

\emph{The conditions.} Let this profile be an equilibrium. Then (i) is $z_2=\bar z$, (ii) is the halving of the two gaps, $F(b_1)=F(L)+v$ and $F(b_2)=F(M)+v$, and (iii) and (iv) are (d) and (e) of Proposition~\ref{prop:exact}. Conversely, let (i) to (iv) hold at the positions \eqref{eq:pin5}. By (i), $q=\tfrac12$. By (ii), $A^R_1=\tfrac{2+c}{6}-\tfrac{1+2c}{6}=\tfrac{1-c}{6}=F(L)-\tfrac c2$ and $A^L_3=\tfrac{5-2c}{6}-\tfrac{4-c}{6}=\tfrac{1-c}{6}=1-F(R)-\tfrac c2$, which is (a) with $v=\tfrac{1-c}{6}$. No position between the outermost holds two candidates, so (b) is empty. The lone candidate earns $\tfrac{4-c}{6}-\tfrac{2+c}{6}=\tfrac{1-c}{3}\ge v$, which is (c). And (iii) and (iv) are (d) and (e). By Proposition~\ref{prop:exact} the profile is an equilibrium. The density conditions of Propositions~\ref{prop:general} and~\ref{prop:interior} are not listed because they are implied: (iii) holds with equality at the ends of each gap, and (iv) at $t=M$.

\emph{Symmetric electorates.} Let $F$ be symmetric about $M=0$ and $a=Q\bigl(\tfrac{5-2c}{6}\bigr)$. Then $L=-a$ and $R=a$, so (i) holds, and the two parts of (ii) are mirror images. The second, $F(\tfrac a2)=\tfrac{4-c}{6}$, is $2F(\tfrac a2)-F(a)-\tfrac12=0$, that is, $g(a)=0$. If it holds at every $c\in[0,1)$, then $2F(\tfrac a2)-F(a)=\tfrac12$ for every $a\in(0,Q(\tfrac56)]$. Differentiating gives $f(\tfrac a2)=f(a)$, so $f(a)=f(a/2^n)\to f(0)$, and $f$ is constant on $[0,Q(\tfrac56)]$. A density that is constant there satisfies it.

\emph{Comparison with four candidates.} Where four candidates on a symmetric electorate need $g(a)\le0$ at $a=Q\bigl(\tfrac{3-c}{4}\bigr)$, five need $g(a)=0$ at $a=Q\bigl(\tfrac{5-2c}{6}\bigr)$. The uniform electorate satisfies this at every weight; its profile is the one in \textcite{Cahan2018-vb} and, at $c=0$, the five-seller profile of \textcite{Lerner1937-yf}. Beyond the uniform case we know of no earlier statement of the theorem, or of the halving next to a lone candidate; at $c=0$ both follow from the conditions of \textcite{Hermsen1992-bs}. A symmetric electorate satisfies it at every weight only if its density is constant between its $1/6$ and $5/6$ quantiles. An electorate that sustains five candidates sustains six, with a second candidate at the median, because (i) to (iii) then suffice; the converse fails.

\emph{Six candidates at the same positions.} Put two candidates at each of $L$, $M$ and $R$. Conditions (a), (b) and (d) of Proposition~\ref{prop:exact} are then (i), (ii) and (iii), with $v=\tfrac{1-c}{6}$, and there is no lone candidate. So an electorate with an equilibrium for five candidates has one for six at the same positions. The converse fails, because six candidates do not need (iv): of $200$ asymmetric electorates built to satisfy (i) and (ii), $24$ sustain both profiles, $63$ only the six-candidate one and none only the five-candidate one (script \texttt{25}). \qed

\smallskip\noindent
\emph{Checks.} The algebra of Theorem~\ref{thm:quantile}, the gain \eqref{eq:gain} and its expansion \eqref{eq:curv} were verified symbolically (\texttt{sympy}) and to $40$ digits (\texttt{mpmath}). The payoff expressions in the proof of Theorem~\ref{thm:quantile} and the window formula were compared with the engine on random electorates, symmetric and asymmetric. Lemma~\ref{lem:binding} and Theorem~\ref{thm:massbalance}(ii) were checked on $600$ random symmetric piecewise-linear densities ($200$ increasing away from the median, $200$ decreasing, $200$ unrestricted) at weights drawn from $[0,0.98]$, with the engine cross-checked against an independent brute-force scorer. No move outside $(-a,a)$ was profitable in any draw; equilibrium and mass-balance agreed in all $455$ draws that satisfied the sign condition with $g$ clear of zero (a further $62$ satisfied it with $|g|\le5\times10^{-4}$ and were not counted); and of the $83$ unrestricted draws that failed the sign condition, mass-balance held without equilibrium in $19$, held with equilibrium in $23$ and failed in $41$. Proposition~\ref{prop:interior}, the identities \eqref{eq:outer} and Theorem~\ref{thm:peaks} were tested numerically on five electorates with one, two and three peaks, at five weights. A small step always paid in $7{,}500$ random profiles with three or more candidates at one interior position, in $14{,}986$ with an interior pair that violates Proposition~\ref{prop:interior}(b), and in $14{,}302$ with a lone interior candidate that violates part~(c). A search for an equilibrium with more than $2n$ candidates, by repeated best replies on a grid from $480$ random starts, reached $80$ profiles at which no move on the grid gained; at each of them some deviation gained more than $10^{-4}$ on a continuous scan. The same search with four candidates on the electorate of Example~\ref{ex:sustain} reached its equilibrium from $2$ of $40$ starts. It uses a grid of $241$ points, and Appendix~\ref{secA:numerical} reports how the outcome depends on the grid. Propositions~\ref{prop:halving} and~\ref{prop:exact} and Theorem~\ref{thm:five} were tested by script \texttt{25}. At $28$ symmetric profiles certified as equilibria by a continuous scan, on the uniform, two-peaked and modulated electorates at four weights, the statements of Proposition~\ref{prop:halving} held to $10^{-12}$. Conditions (a) to (e) agreed with a continuous scan on $1{,}602$ profiles with five to eight candidates, on symmetric and asymmetric electorates, and both equilibria and non-equilibria occurred among them. A symmetric change of the modulated electorate that made the two halves of a gap differ let some candidate gain exactly that difference, in each of $12$ cases. These tests can refute a statement and cannot prove one. Scripts are listed in Appendix~\ref{secA:numerical}.

\subsection*{The conditions of Eaton and Lipsey}
\begin{proposition}[The conditions of Eaton and Lipsey are not sufficient]\label{prop:el}
Let $c=0$ and $m=4$, and let the electorate have support $S=[-3,3]$ and density
\[
  f(x)=\tfrac{25}{96}\Bigl[\tfrac1{50}+2\,B\bigl(|x|;\tfrac12,\tfrac{9}{20}\bigr)+\tfrac85\,B\bigl(|x|;\tfrac{23}{10},\tfrac35\bigr)\Bigr],
\]
where $B(y;y_0,w)=\cos^2\!\bigl(\pi(y-y_0)/(2w)\bigr)$ for $|y-y_0|\le w$ and $B=0$ otherwise. Let $\pm q$ be the quartiles. The profile $[-q,-q,q,q]$ satisfies conditions (3.i)--(3.iv) of \textcite[Model~3]{Eaton1975-qa}, (3.iv) strictly, yet it is not an equilibrium: a candidate at $q$ who moves to $0$ raises her share of the voters from $\tfrac14$ to more than $\tfrac5{12}$.
\end{proposition}

\noindent\emph{Proof.} The density is even and continuously differentiable, since $\cos^2$ has zero slope at the ends of each bump. In $|x|$ the bumps occupy $[0.05,0.95]$ and $[1.7,2.9]$, which are disjoint, and a whole bump integrates to $w$, so the total mass is $\tfrac{25}{96}\cdot2\bigl(\tfrac{3}{50}+2\cdot\tfrac9{20}+\tfrac85\cdot\tfrac35\bigr)=1$. Write $H(y)=\int_0^yf$ for $y\ge0$. At $y=1.7$ the inner bump is complete and the outer one has not begun, so $H(1.7)=\tfrac{25}{96}\cdot\tfrac{467}{500}<\tfrac14=\tfrac{25}{96}\cdot\tfrac{480}{500}$; at $y=2.9$ both are complete, so $H(2.9)=\tfrac{25}{96}\cdot\tfrac{959}{500}>\tfrac14$. Hence $q\in(1.7,2.9)$, where the outer bump is positive, and $f(q)>\tfrac{25}{96}\cdot\tfrac1{50}=\tfrac1{192}=f(0)=f(\pm3)$.

Eaton and Lipsey treat a paired firm's short side as empty. Of the right pair, the inner firm then serves $(0,q)$ and the outer firm $(q,3]$, $\tfrac14$ each, which at this profile is also each candidate's share when a pair splits its voters equally. Every whole market therefore equals every long-side market, which gives (3.i); both peripheral firms are paired, which is (3.ii); and no firm is unpaired, so (3.iii) is vacuous. For both firms of a pair the short-side boundary is $q$. The long-side boundary is $0$ for the inner firm and the end of the market for the outer one, so (3.iv) requires $f(q)\ge f(0)$ and $f(q)\ge f(3)$, and both hold strictly. (For the outer firm, whose long-side boundary cannot move, Eaton and Lipsey's own argument makes (3.iv) vacuous; it holds under either reading.)

A candidate at $q$ who moves to $0$ has neighbors at $-q$ and $q$, and serves $(-\tfrac q2,\tfrac q2)$, a share of $2H(\tfrac q2)$. Since $\tfrac q2>0.85>\tfrac12$, the inner bump alone gives $2H(\tfrac q2)\ge2\cdot\tfrac{25}{96}\cdot2\int_{0.05}^{0.85}B\bigl(u;\tfrac12,\tfrac9{20}\bigr)\,du=\tfrac{25}{48}\bigl[0.8+\tfrac{9}{20\pi}\sin\tfrac{7\pi}{9}\bigr]>\tfrac{25}{48}\cdot0.8=\tfrac5{12}$. \qed

The condition that fails at this profile is the first condition of Theorem~1 of \textcite{Hermsen1992-bs}, which the list of Eaton and Lipsey does not contain.

\section{Open extension: aimed opposition and tactical voters}\label{secA:strategic}
Three behavioral channels lie outside the model, and we have no results on them. \emph{(i)} A vote against may be aimed at an alternative's prominence, wherever it stands, as on a ranked feed. Lemma~\ref{lem:extremes} would then no longer place opposition on the outermost candidates. \emph{(ii)} Casting a vote against may harden the voter who casts it, which changes the electorate itself. \emph{(iii)} Voters may vote against tactically, for instance against the expected winner or the nearest rival of their favorite, where the model has them vote against the candidate furthest from them. This changes both a candidate's payoff from staying and its payoffs after moving, so which deviations pay could change in either direction; we have not determined which. Each channel could weaken or reverse the conclusions, and none is analyzed here.

\section{Open extension: turnout}\label{secA:participation}
If the probability of voting varies with a voter's position but not with the candidates' positions, the model is unchanged once $F$ is read as the distribution of those who vote. Turnout that responds to where the candidates stand is not treated. \textcite{Jones2022-hy} model two candidates with a cost of voting that deters voters who are indifferent between them, and find that it can keep the candidates from converging.

\section{Open extension: two dimensions and the horseshoe}\label{secA:geometry}
Two natural extensions are left as future work, because the qualitative direction is not yet settled: the electorate on a plane, and a horseshoe configuration. A minimal two-dimensional experiment (four candidates on a circle under a radially symmetric normal electorate, with $+1$ for the nearest and $-c$ for the furthest by Euclidean distance) found the center-deviation gain to be \emph{smaller} in the plane than on the line. If anything, then, a dispersed configuration is easier to sustain in two dimensions. We do not draw a conclusion from this: it is one operationalization, the line and plane cases are not perfectly matched, and only the central deviation was examined. A proper two-dimensional treatment, with a matched electorate and the full deviation set, is required before any directional claim can be made.

\section{Numerical details and reproduction}\label{secA:numerical}
The scripts are in the replication package at \url{https://doi.org/10.5281/zenodo.25623687} (folder \texttt{code/best-worst-nonuniform/}). The engine scores any profile on a continuum electorate from its distribution function, with candidates at one position sharing equally. It is cross-checked against an independent brute-force scorer and against the uniform closed forms of \textcite{Cahan2018-vb} for four, five and six candidates. For six candidates we take the inner position to be $(3+c)/8$, which is what their Theorem~4.3 gives; the value printed in their six-candidate example, $\tfrac38(1+c)$, agrees with it only at $c=0$ and is not an equilibrium at the other weights we tried, with the outer pairs at the quantiles $(1+3c)/8$ and $1-(1+3c)/8$. The profile we use is one member of a family. By Proposition~\ref{prop:exact}, on the uniform electorate the profile with the lone candidates at the quantiles $p$ and $1-p$ and the outer pairs at $(p+c)/3$ and $1-(p+c)/3$ is an equilibrium for every $p\in[\tfrac{3+c}{8},\tfrac12)$, and $p=\tfrac{3+c}{8}$ is the member in which each half of the central gap holds as many voters as the others (script \texttt{25}). With six candidates the weight therefore does not fix the positions. At $c=0$ the family is that of \textcite[pp.~269--270]{Selten1979-tc}, who moves the outer pairs inward by $h$ and the lone parties by $3h$, for $0<h\le\tfrac1{24}$, from the profile with $p=\tfrac38$; his limit $h=\tfrac1{24}$, two parties at each of $\tfrac16$, $\tfrac12$ and $\tfrac56$, lies outside the family.

\begin{figure}[t]
\centering
\includegraphics[width=\linewidth]{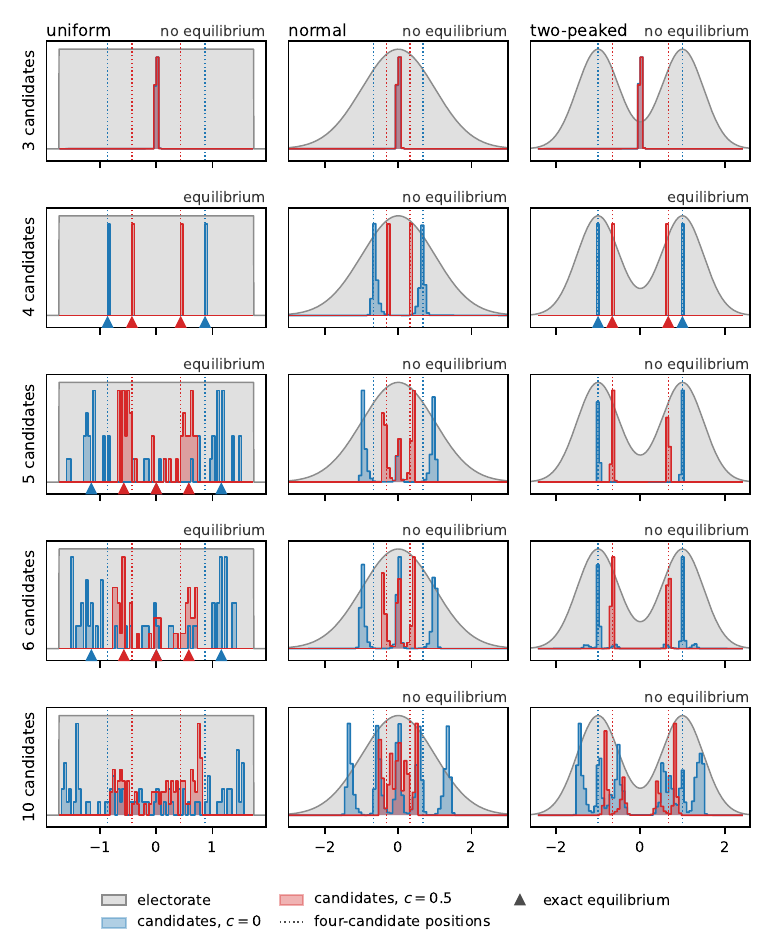}
\caption{Where candidates stand. Rows: 3, 4, 5, 6 and 10 candidates. Grey: the density of the electorate. Blue and red: the share of time that simulated candidates spend at each position at $c=0$ and $c=0.5$, under the local rule. Dotted lines: the four-candidate positions of Theorem~\ref{thm:quantile}. Triangles: an exact equilibrium, from Theorem~\ref{thm:quantile} for four candidates and from the uniform profiles of \textcite{Cahan2018-vb} for five and six (for six, one member of a family; Appendix~\ref{secA:numerical}). The label above a panel states what the theory gives. The ten-candidate uniform panel has no label because no profile was checked there. The colored areas record simulated paths and are not equilibria.}
\label{fig:positions}
\end{figure}

\begin{figure}[t]
\centering
\includegraphics[width=\linewidth]{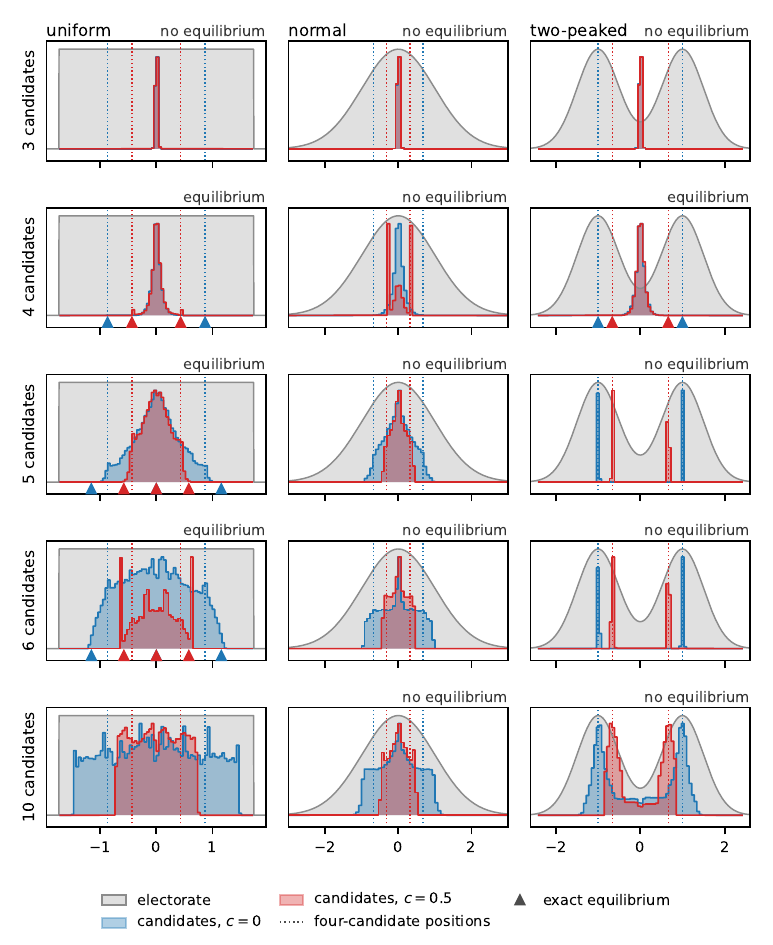}
\caption{Where candidates stand under the global rule. The elements are those of Figure~\ref{fig:positions}.}
\label{fig:positions-br}
\end{figure}

\begin{figure}[t]
\centering
\includegraphics[width=0.85\linewidth]{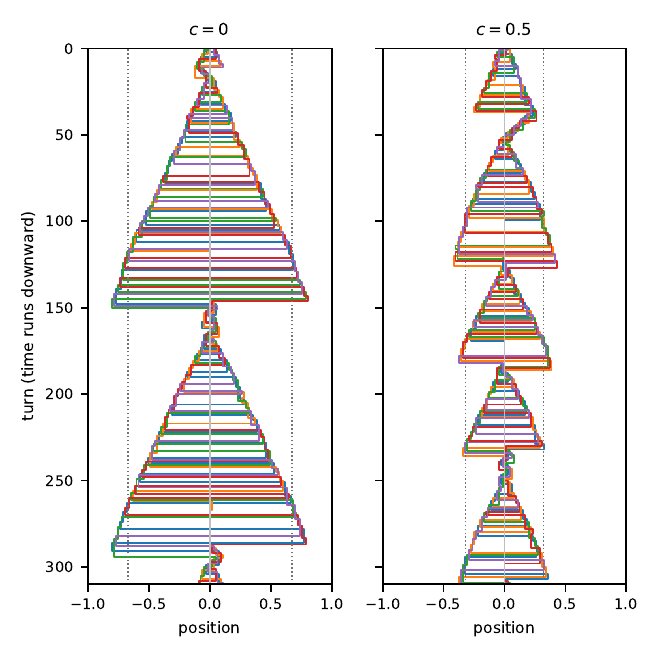}
\caption{One run, move by move. Five candidates on the normal electorate under the global rule, started side by side at the median. Each line is a candidate. Time runs downward, one candidate's turn per step. Left: $c=0$; right: $c=0.5$. Grey line: the median. Dotted lines: the four-candidate positions of Theorem~\ref{thm:quantile}.}
\label{fig:path}
\end{figure}

\paragraph{Scripts.}
\texttt{01} to \texttt{04}: the engine, the symbolic derivation and a high-precision evaluation of the center gain. \texttt{05} to \texttt{08}: five and six candidates. \texttt{11}: Proposition~\ref{prop:median} and the two-dimensional experiment of Appendix~\ref{secA:geometry}. \texttt{12}: Lemma~\ref{lem:binding}, Theorem~\ref{thm:massbalance}, the smoothed variant of Example~\ref{ex:nonmonotone} and the random sweep described in Appendix~\ref{secA:proofs}. \texttt{13}: existence at different weights for a fixed electorate. \texttt{14}: the symbolic identities and the exact numbers of Example~\ref{ex:nonmonotone}. \texttt{15}: the steps of Theorem~\ref{thm:quantile} and Corollary~\ref{cor:curv}(a). \texttt{16} and \texttt{16b}: the conditions of \textcite{Eaton1975-qa} and the density of Proposition~\ref{prop:el}. \texttt{17}: Table~\ref{tab:four} and Figure~\ref{fig:slice}. \texttt{18}: the asymmetric electorate of Remark~\ref{rem:asym}. \texttt{19}: Remark~\ref{rem:two}. \texttt{20}: the first set of adjustment simulations, and \texttt{23} the figures quoted from them. \texttt{21}: Proposition~\ref{prop:interior}, the identities \eqref{eq:outer} and Theorem~\ref{thm:peaks}. \texttt{22}: Figures~\ref{fig:positions} and~\ref{fig:positions-br}. \texttt{24}: Figure~\ref{fig:path} and the count of cycles. \texttt{25}: Propositions~\ref{prop:halving} and~\ref{prop:exact} and Theorem~\ref{thm:five}.

\paragraph{Electorates of Section~\ref{subsec:thmB}.}
In Example~\ref{ex:nonmonotone} even a small step inward pays, because the density just inside the flank is below the density at the median. So the example also fails the second necessary condition of Theorem~\ref{thm:massbalance}(i), and shows only that mass-balance alone is not sufficient; we do not claim that the two conditions together suffice. The steps break the continuity the setup asks of $f$, so the formal witness is a smoothed version, which has it and changes the numbers only slightly: with the flanks kept at $a=1$, now at $c\approx0.070$, $g\approx-0.042$, and a move to about $t=0.79$ gains about $0.060$.
The smoothed variant of Example~\ref{ex:nonmonotone} convolves the step density with a Gaussian kernel of standard deviation $0.01$; it keeps the flanks at $a=1$, which puts the weight at $c\approx0.070$. The two-peaked electorate of Example~\ref{ex:sustain}, Table~\ref{tab:four} and Figure~\ref{fig:slice} is an equal mixture of normal distributions centered at $\pm1$ with standard deviation $\tfrac12$. The third electorate of Figure~\ref{fig:slice} has density proportional to $\varphi(x)\bigl[1-0.1\,e^{-x^2/(2\cdot0.05^2)}\bigr]$, where $\varphi$ is the standard normal density. The fourth puts mixture weight $0.98$ on the two-peaked mixture and $0.02$ on a normal distribution with mean $0$ and standard deviation $0.1$. The profile is counted as an equilibrium when the largest value of $W(t)-\bigl(F(a)-\tfrac12\bigr)$ over $8{,}000$ points $t\in[0,a)$ is below $10^{-12}$. The thresholds in Remark~\ref{rem:slice} use the weights $0,0.01,\dots,0.99$; the figure uses a grid twice as fine. The asymmetric electorate of Remark~\ref{rem:asym} puts mixture weight $0.505$ on a normal distribution centered at $-1$ and $0.495$ on one centered at $1$, both with standard deviation $\tfrac12$. Script \texttt{18} evaluates $\delta(s)/s^2$ to $40$ digits at the $5{,}000$ points $s=k/20{,}000$, which cover $c\in[0,1)$. It stays between $1.2$ and $47$, so $\delta$ has no zero there, and as $s\to0$ it approaches $-f'(M)/f(M)^3\approx46.7$, with $f'(M)\approx-0.061$, as Remark~\ref{rem:asym} predicts. These values are not interval-certified.

\paragraph{Larger fields.}
On four symmetric electorates with one or two peaks (normal, Laplace, Student $t_3$ and an equal mixture of normals centered at $\pm0.9$) Theorem~\ref{thm:peaks} excludes an equilibrium with five or six candidates, and the numerical checks agree (Table~\ref{tab:m5}). An electorate can be built to meet the conditions of Theorem~\ref{thm:five} at a given weight: multiply the uniform density between the pairs at $\pm b$ by $1+\varepsilon\cos(2\pi x/b)$. With $\varepsilon=0.3$ it has three peaks, and it sustains five candidates at the weight it is built for and at no higher one.
The electorates of Table~\ref{tab:m5} have unit variance: uniform, normal, Laplace, Student $t_3$, and an equal mixture of normal distributions centered at $\pm0.9$ with standard deviation $\sqrt{0.19}$, which is not the two-peaked electorate of Example~\ref{ex:sustain}. Table~\ref{tab:m5} gives the five-candidate results. There the profile is $(2,1,2)$, two pairs and a lone candidate at the median, with the outer pairs at the root $b$ of $2F(b)-F(b/2)=1-c/2$, which is \eqref{eq:outer}. By Theorem~\ref{thm:five} an equilibrium would also need $F(b)=(5-2c)/6$. On the normal electorate at $c=0$ the root has $F(b)=0.848$, against $0.833$. The gainer is an outer candidate on the three single-peaked electorates, where the density condition of Proposition~\ref{prop:general}(a) fails, and the median candidate on the two-peaked one. With six candidates Theorem~\ref{thm:peaks} excludes an equilibrium on all four non-uniform electorates. For $(2,2,2)$ script \texttt{05} searches the position $b$ of the outer pairs on $120$ points of $[0.05,3]$ and then on $60$ points around the best of them. The smallest gain from a best deviation, at $c=0$ and $c=\tfrac12$ in turn, was $0.017$ and $0.0019$ on the normal electorate and $0.12$ and $0.054$ on the two-peaked one, against $0.00007$ and $0.00008$ on the uniform. Those two figures measure the resolution of the search: on the uniform electorate the profile with the outer pairs at the $(1+2c)/6$ and $(5-2c)/6$ quantiles leaves every deviation below $10^{-15}$. For $(2,1,1,2)$, script \texttt{06} solves the first-order conditions of all six candidates for symmetric profiles $[-b,-b,-d,d,b,b]$: the outer pairs need $2F(b)-F(\tfrac{b+d}{2})=1-\tfrac c2$ and the lone candidates $f(\tfrac{b+d}{2})=f(0)$. At the closed-form uniform positions every gain from a deviation is below $10^{-15}$. On the two-peaked electorate the solution at $c=0$ is $b=1.774$, $d=1.505$, where an outer candidate gains $0.447$. The density condition of Proposition~\ref{prop:general}(a) fails there, $f(b)=0.061<f(\tfrac{b+d}{2})=0.108$, so a small step inward already pays. At $c=\tfrac12$ there is none. The electorate built in this way, which we call modulated, has density $h\bigl[1+\varepsilon\cos(2\pi x/b)\bigr]$ on $[-b,b]$ with $h=(1-c)/(3b)$, and exponential tails of mass $(1+2c)/6$ each that join it continuously at $\pm b$. The electorate is built anew for each weight. With $\varepsilon=0.3$ the largest gain from a deviation at $(2,1,2)$ is below $10^{-15}$ at each of the four weights. The density has three peaks, at $0$ and at $\pm b$. Between the pairs the reason is visible: the median candidate's window is a full period of the modulation, and every window an outer candidate can reach there is half a period that loses mass. Moves beyond the pairs were checked only numerically. Each half of the stretch from the median to a pair holds half a period of the modulation, so condition (ii) of Theorem~\ref{thm:five} holds. Built for a weight $c_0$ and used at a higher one, the electorate has no equilibrium with five candidates: the pairs would stand at $\pm a$ with $a<b$, where $g(a)=h\varepsilon\tfrac{b}{\pi}\sin\bigl(\tfrac{\pi a}{b}\bigr)\bigl[1-\cos\bigl(\tfrac{\pi a}{b}\bigr)\bigr]>0$ with $h=(1-c_0)/(3b)$. At the lower weights we tried there is none either (script \texttt{25}).

\begin{table}[t]
\centering
\begin{tabular}{lcccc}
\toprule
electorate & $c=0$ & $c=0.25$ & $c=0.5$ & $c=0.75$ \\
\midrule
uniform & $0$ & $0$ & $0$ & $0$ \\
normal & $0.045$ (outer) & $0.015$ (outer) & $0.0039$ (outer) & $0.00046$ (outer) \\
Laplace & $0.12$ (outer) & $0.050$ (outer) & $0.018$ (outer) & $0.0039$ (outer) \\
Student $t_3$ & $0.083$ (outer) & $0.025$ (outer) & $0.0063$ (outer) & $0.00073$ (outer) \\
two-peaked & $0.12$ (median) & $0.088$ (median) & $0.054$ (median) & $0.020$ (median) \\
\bottomrule
\end{tabular}
\caption{Five candidates: the largest gain from a deviation at the profile $(2,1,2)$ with the outer pairs at the root of \eqref{eq:outer}, and the candidate who gains most. Zero means below $10^{-15}$. Computed by \texttt{08\_m5\_212.py}.}
\label{tab:m5}
\end{table}

\paragraph{Adjustment simulations.}
The first set of runs has $3$ to $10$ candidates at the weights $0$, $0.25$, $0.5$ and $0.75$ on three electorates: the uniform, the normal and the two-peaked electorate of Example~\ref{ex:sustain}. We measure the \emph{spread} of a field by the mean distance of its candidates from the median, in shares of the electorate. At the pinned profile of Theorem~\ref{thm:quantile} it is $(1-c)/4$. Figure~\ref{fig:positions} shows where the candidates are under the local rule.

Two things can be read from the runs. First, three candidates stay in a pack near the median. The pack never comes to rest, and its spread shrinks with the grid step: it is at most $0.07$ on the coarsest grid and below $0.01$ on the two finer ones. Second, with five to ten candidates the field is narrower at a higher weight. The spread is lower at $c=0.75$ than at $c=0$ in all $108$ combinations of field size, electorate, rule and grid, and it falls at each step from $0$ to $0.75$ in $105$ of them. How wide the field is depends on the rule: the outermost candidates stand at or inside the four-candidate quantiles under the global rule and outside them under the local one. On the two-peaked electorate, five and six candidates are mostly near those quantiles under both rules. With four candidates, whose equilibrium is known, the local rule finds it on the uniform and the two-peaked electorate, while the global rule often ends in a pack near the median, depending on the grid. These runs cover two rules on three electorates with at most ten candidates. A profile at which candidates on a grid stop moving is not an equilibrium of the game: the normal electorate has none, and some runs on it stop all the same.

Script \texttt{20} runs this first set. The grid is equally spaced between the $0.1\%$ and $99.9\%$ quantiles of the electorate, and two candidates may share a point. A grid is needed because on a continuum a best reply is often just beside a rival and is not attained. Each case has eight starts of $600$ rounds, with starting positions drawn at random from the grid. A candidate moves only if the move gains more than $10^{-9}$, and ties between best points are broken at random. The local window is $0.05$ standard deviations of the electorate on either side. It therefore reaches $1.6$ to $2.9$ grid points on either side on the coarsest grid, depending on the electorate, and $6.5$ to $11.6$ on the finest. The electorates are the uniform, the standard normal, and the equal mixture of normal distributions centered at $\pm1$ with standard deviation $\tfrac12$. Positions are recorded as quantiles in every round after the first $200$. All runs were repeated on grids of $201$ and $801$ positions, which gives $108$ combinations of field size, electorate, rule and grid for five to ten candidates, each at four weights. Table~\ref{tab:spread} gives the mean spread, and Figure~\ref{fig:positions-br} repeats Figure~\ref{fig:positions} for the global rule.

\begin{table}[t]
\centering
\begin{tabular}{llcccc}
\toprule
rule & electorate & $c=0$ & $c=0.25$ & $c=0.5$ & $c=0.75$ \\
\midrule
global & uniform & $0.163$ & $0.130$ & $0.094$ & $0.055$ \\
global & normal & $0.157$ & $0.119$ & $0.085$ & $0.050$ \\
global & two-peaked & $0.223$ & $0.168$ & $0.117$ & $0.059$ \\
local & uniform & $0.279$ & $0.222$ & $0.150$ & $0.073$ \\
local & normal & $0.252$ & $0.172$ & $0.109$ & $0.053$ \\
local & two-peaked & $0.249$ & $0.193$ & $0.129$ & $0.066$ \\
\midrule
\multicolumn{2}{l}{pinned profile, $(1-c)/4$} & $0.250$ & $0.188$ & $0.125$ & $0.063$ \\
\bottomrule
\end{tabular}
\caption{Simulated spread: the mean distance of a candidate from the median, in shares of the electorate, averaged over five to ten candidates and the three grids. The last row is the spread of the four-candidate pinned profile, for comparison. Computed by \texttt{23\_adjustment\_summary.py} from the output of \texttt{20\_adjustment\_dynamics.py}.}
\label{tab:spread}
\end{table}

Each rule has $216$ cases with five to ten candidates: six field sizes, three electorates, three grids and four weights. The three of the $108$ settings above in which the spread does not fall at each step are all global-rule runs with five candidates: on the normal electorate on the coarsest and the finest grid, and on the two-peaked electorate on the finest grid. Relative to $(1-c)/4$ the spread averages $0.78$ under the global rule and $1.03$ under the local one. The outermost candidates stand at or inside the four-candidate quantiles $(1+c)/4$ and $(3-c)/4$, to within $0.02$, in $191$ of them under the global rule and in $29$ under the local rule, where on average they stand $0.07$ outside them. The share of runs with five to ten candidates that end at a profile from which no move on the grid gains is $0.26$ on the uniform electorate, $0.07$ on the normal and $0$ on the two-peaked one under the global rule, and $0.01$, $0.07$ and $0$ under the local rule. The normal electorate has no equilibrium, so the profiles at which runs stop on it are produced by the grid. With four candidates the local rule comes to rest in every run on the uniform and the two-peaked electorate, on all three grids, and the candidates are within $0.05$ of the pinned quantiles at least $97\%$ of the time. On the normal electorate they are within $0.05$ of the pinned quantiles at least $91\%$ of the time. Under the global rule the outcome depends on the grid and the weight. On the finest grid the four candidates form a pack near the median on the uniform and the two-peaked electorate at every weight, with a spread of at most $0.013$. On the coarsest grid, on the uniform electorate at $c=0.5$ and $c=0.75$, every run comes to rest and the candidates are within $0.05$ of the pinned quantiles at least $95\%$ of the time. On the finest grid, global-rule runs with four candidates end at a profile from which no move on the grid gains in at most $12\%$ of runs on the uniform electorate and in none on the two-peaked one. Started at the pinned profile snapped to the grid, neither rule moves in any of the $48$ of $72$ cases in which the snapped profile offers no gain on the grid. In the other $24$, snapping creates a small gain on the uniform or the two-peaked electorate ($8$ cases), or the normal electorate has no equilibrium ($16$). So the global rule does not leave the four-candidate equilibrium, but from random starts it often fails to reach it. With four candidates the spread is lower at $c=0.75$ than at $c=0$, and falls at each step, in all $9$ combinations of electorate and grid under the local rule. Under the global rule it is lower in $3$ and falls at each step in none. On the two-peaked electorate, five and six candidates are within $0.05$ of the four-candidate quantiles in $91\%$ of candidate-rounds on average ($94\%$ under the global rule, $88\%$ under the local one), against $46\%$ on the uniform and $43\%$ on the normal electorate.

Figure~\ref{fig:path} follows one run move by move: five candidates on the normal electorate under the global rule, started side by side at the median. Most moves are jumps over a rival to the outside of the pack, so the field widens. Once it is wide enough, one candidate moves into the empty middle, the others follow, and the pack forms again at the median. \textcite{Lerner1937-yf} describe the same cycle for three sellers on a line, and \textcite{Eaton1975-qa} for firms on a disc. At $c=0.5$ the same cycle is narrower.

Script \texttt{24} traces single runs under the global rule from a start side by side at the median, with four seeds on each of the three grids and $80$ rounds. A regrouping is a turn at which the width of the field, in quantiles, falls from above $0.1$ to less than half of its value on the turn before. At $c=0$ and $c=0.5$ together, at least one regrouping occurred in $71$ of the $72$ runs with five, six and ten candidates on the normal electorate and in $65$ of $72$ on the uniform one, where five and six candidates have an equilibrium. On the two-peaked electorate it occurred in $13$ of $48$ runs with five and six candidates and in $16$ of $24$ with ten. On the normal electorate the outermost candidate was, on the turn before a regrouping and on average over the runs on a grid, between $0.15$ and $0.34$ of the electorate from the median at $c=0$ and between $0.12$ and $0.18$ at $c=0.5$, depending on the field size and the grid. In the run of Figure~\ref{fig:path} at $c=0$, $254$ of $266$ moves jump over at least one rival, and $234$ of those go outward.

\begin{figure}[t]
\centering
\includegraphics[width=\linewidth]{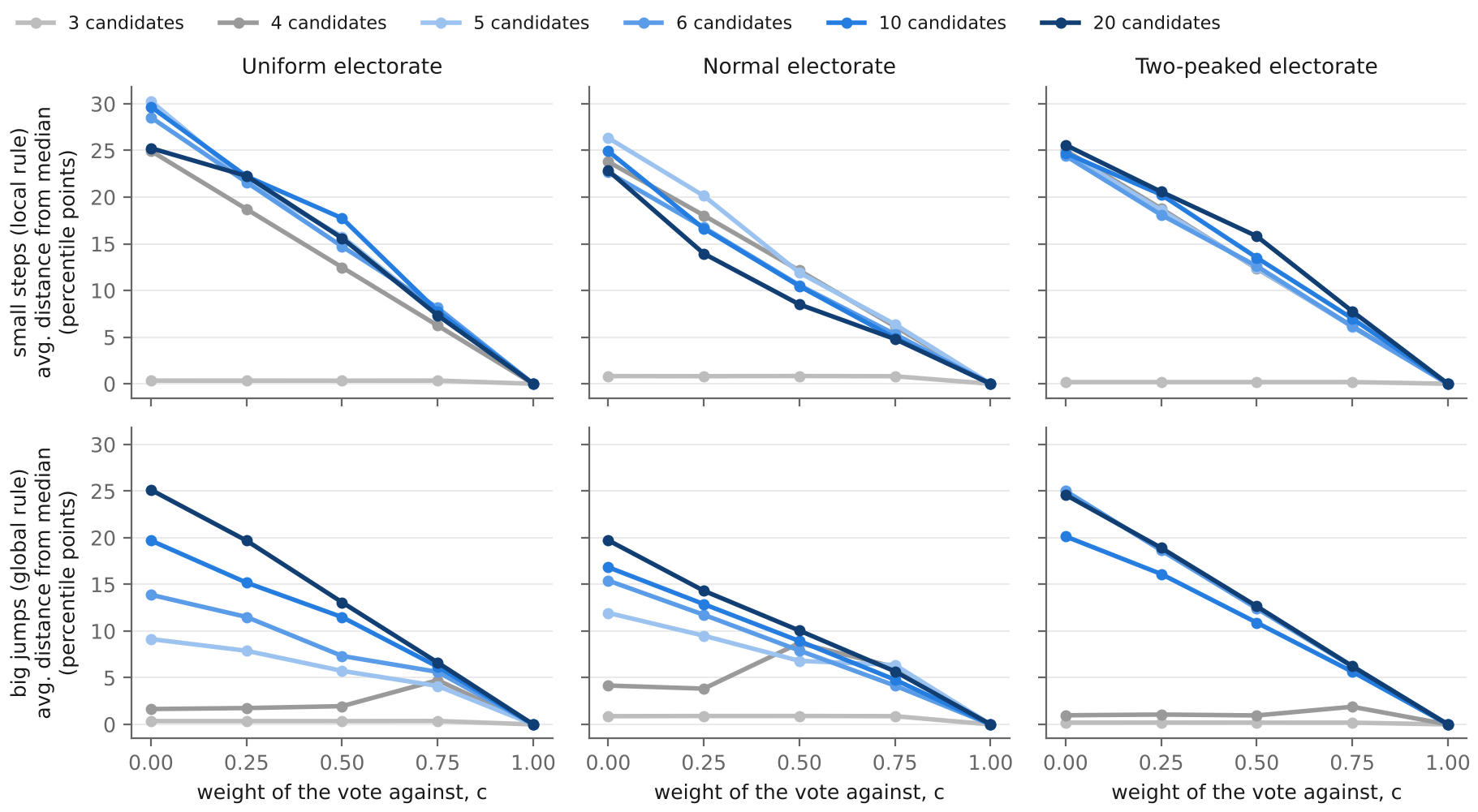}
\caption{Spread against the weight $c$: the average distance of a candidate from the median voter, in percentile points. Top row: local rule; bottom row: global rule. One line per field size. Second set of runs.}
\label{fig:spread-all}
\end{figure}

\begin{figure}[t]
\centering
\includegraphics[width=\linewidth]{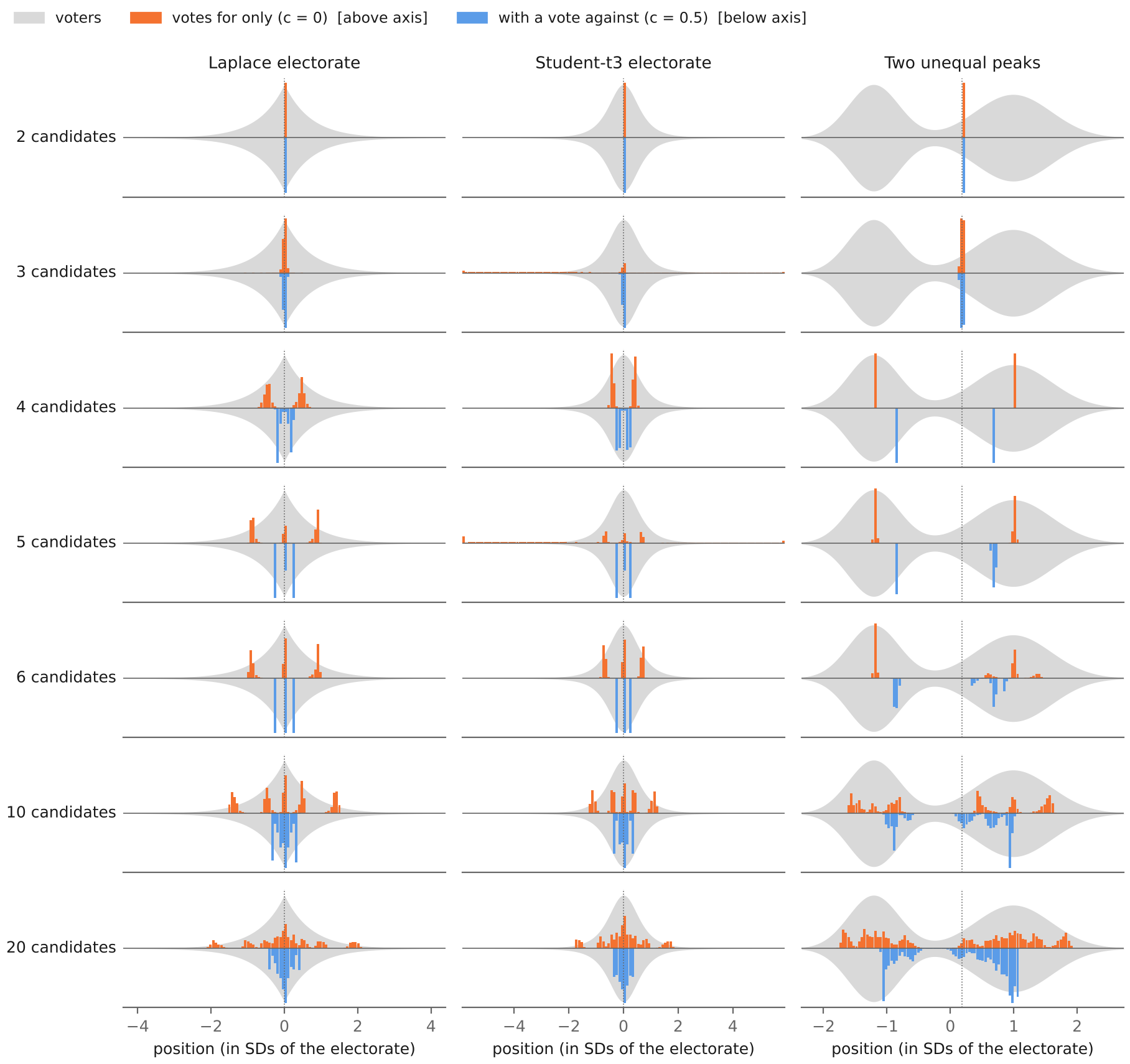}
\caption{Where candidates stand on three further electorates, under the local rule: the share of time at each position with votes for only (above each line) and at $c=0.5$ (below). Grey: the density of the electorate. Dotted line: the median voter. Simulated paths, not equilibria.}
\label{fig:positions-more}
\end{figure}

\begin{figure}[t]
\centering
\includegraphics[width=\linewidth]{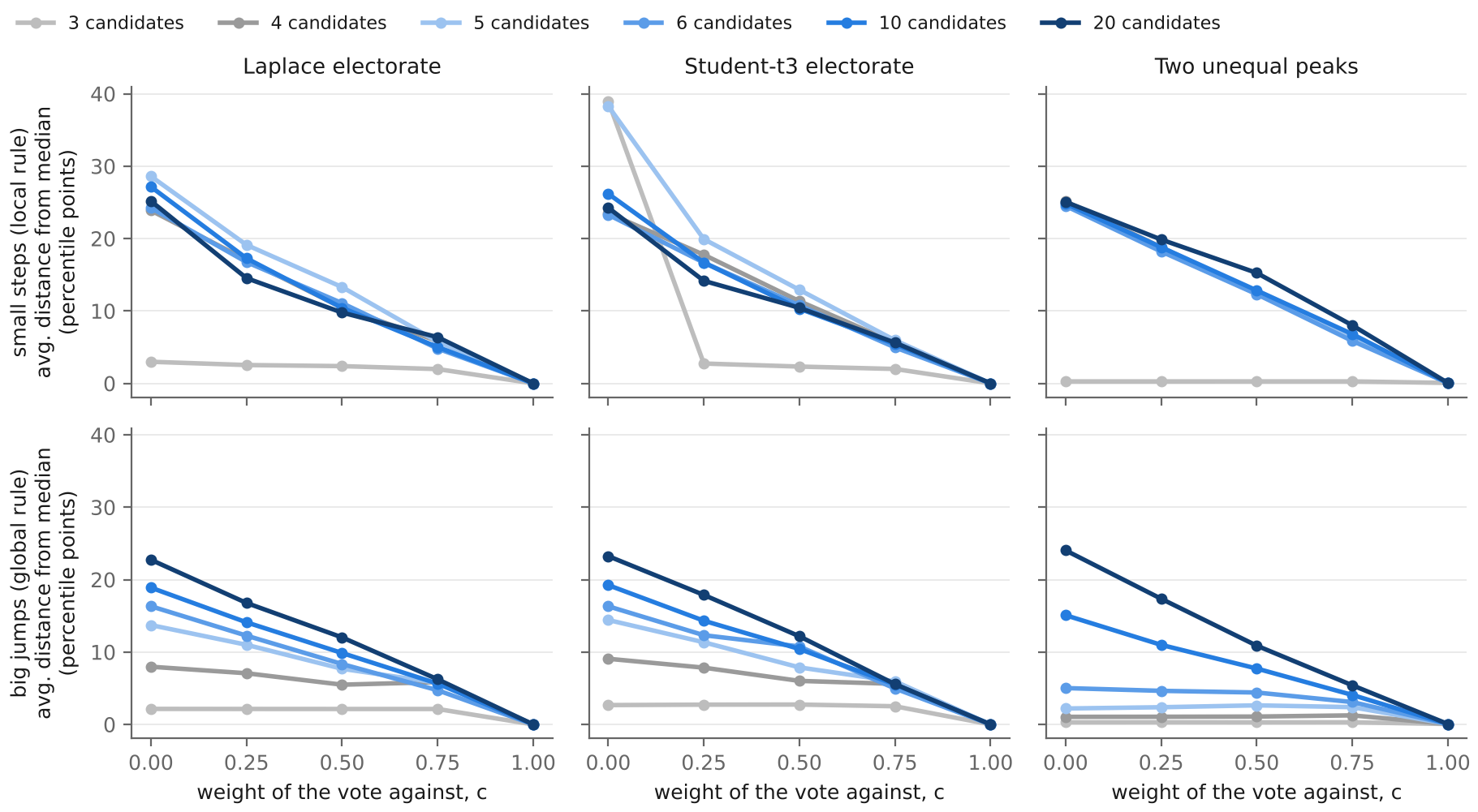}
\caption{Spread against the weight $c$ on the three further electorates, as in Figure~\ref{fig:spread-all}. The high values at $c=0$ with three and five candidates on the Student $t_3$ electorate under the local rule reflect slow convergence from the tails; in longer runs they are $2$ and $27$ points.}
\label{fig:spread-more}
\end{figure}

Scripts \texttt{27} and \texttt{28} run the second set of simulations of \S\ref{subsec:general-m} with the engine of script \texttt{20}, unchanged: a grid of $401$ points, both rules, $2$, $3$, $4$, $5$, $6$, $8$, $10$ and $20$ candidates, the weights $0$, $0.25$, $0.5$, $0.75$ and $1$, and six random starts of $600$ rounds with the first $200$ dropped. Script \texttt{27} uses the uniform, normal and two-peaked electorates. Script \texttt{28} uses the Laplace and the Student $t_3$, both scaled to unit standard deviation, and the unequal two-peaked mixture of script \texttt{21} (normal distributions centered at $-1$ and $1.2$ with standard deviations $0.4$ and $0.6$ and mixture weights $0.45$ and $0.55$). The $60$ settings of \S\ref{subsec:general-m} are the five field sizes from five candidates up, on six electorates under two rules. Script \texttt{29} draws Figures~\ref{fig:intro}, \ref{fig:exact}, \ref{fig:with} and~\ref{fig:spread-all} to~\ref{fig:spread-more}; Figure~\ref{fig:exact} uses no simulation. Figure~\ref{fig:spread-all} gives the spread against the weight $c$ for every field size, electorate and rule, and Figures~\ref{fig:positions-more} and~\ref{fig:spread-more} repeat Figures~\ref{fig:with}(a) and~\ref{fig:spread-all} for the three further electorates.

On the Student $t_3$ electorate the grid reaches far into the tails and the local window covers one grid step on either side, so a candidate that starts far out needs a few hundred rounds to come in. Two cells of script \texttt{28}, with three and with five candidates under plurality, still contain such starts after the $200$ rounds dropped, which is why they stand at $39$ and $38$ points. Script \texttt{30} repeats the plurality cells with three to six candidates on the normal, the Laplace and the Student $t_3$ electorates from $40$ starts of $1{,}500$ rounds. On the Student $t_3$ electorate the spread over rounds $200$ to $600$ is about $40$ points with three candidates and $41$ with five; after round $600$ it is $2$ and $27$, and no start remains far out. No other cell changes by more than $0.6$ points. In none of these runs with five or six candidates did a round in the last $100$ pass without a move.

\paragraph{Earlier plurality results.}
\textcite{Eaton1975-qa} state their four conditions as necessary and sufficient, with the sufficiency proof omitted. For a uniform distribution, \textcite{Lerner1937-yf} find no stable position for three sellers, pairs at the quartiles for four, and one at the median between two pairs for five. \textcite{Selten1979-tc}, first published in 1971, proves six necessary and sufficient conditions and finds a continuum from six parties on, as do Eaton and Lipsey. \textcite{Denzau1985-nf} prove a characterization that they describe as essentially the same as Eaton and Lipsey's. For a general distribution, \textcite{Hermsen1992-bs} give necessary and sufficient conditions, among them that no relocation may collect more votes than any party has. \textcite{Fournier2019-ki} shows that four firms in equilibrium stand in pairs at the quartiles with the median midway between them, and constructs an approximate equilibrium for many firms. Eaton and Lipsey's four conditions lack that test. They cover two kinds of move only: the first compares a firm's market with what it could take by pairing with another firm, and the other three concern small moves. None tests a relocation into the middle of a gap. Proposition~\ref{prop:el} in Appendix~\ref{secA:proofs} gives a continuously differentiable density on which four firms paired at the quartiles satisfy all four conditions, yet a firm that relocates to the center raises its market from $\tfrac14$ to about $0.48$. For four candidates the missing condition is Hermsen and Verbeek's, which is Lemma~\ref{lem:binding} at $c=0$: no relocation between the pairs may collect more voters than staying. The last of Eaton and Lipsey's conditions, for the inner firm of each pair, is what this condition requires at the two ends of the gap.

\paragraph{Second set of runs: details.}
Under the global rule and with four candidates, from plurality to $c=0.75$ the spread falls on the Laplace and the Student $t_3$ electorates, but it rises from $4$ to $6$ points on the normal, from $2$ to $5$ on the uniform and from $1$ to $2$ on the two-peaked one, and it changes by less than half a point on the unequal two-peaked one. In the second set of runs two candidates stand at the median at every weight, and three stay in a pack there. The one exception, a Student $t_3$ field of three, also returns to the median in longer runs. Under the local rule five or six candidates on the normal electorate often stand with one candidate near the median between two groups well out (Figures~\ref{fig:intro} and~\ref{fig:with}); they keep making small moves, but the spread stays the same over $1{,}500$ rounds.

\paragraph{The conditions of Eaton and Lipsey.}
Proposition~\ref{prop:el} gives the density used in \S\ref{sec:lit} and proves the claim made there. Numerically, its quartiles are at $\pm1.886$, where the density is $0.096$, against $\tfrac1{192}\approx0.005$ at the median and at the ends of the market, and a firm that relocates to the median serves $0.479$. The gain does not depend on exact pairing or on the flat stretches of the density: it persists when paired firms stand up to $0.05$ apart, and when $0.001\,x^2$ is added inside the bracket, so that the density is constant on no interval, the relocating firm still serves $0.477$. On random symmetric piecewise-linear densities on $[-3,3]$ that meet all four conditions, with more density at the upper quartile than at the median and at least as much as at the ends of the market, pairs at the quartiles failed to be an equilibrium in $1{,}619$ of $4{,}000$ draws.

\end{document}